\documentclass[12pt]{article}
\usepackage{algorithm, algpseudocode}
\usepackage{amssymb, amsmath, amsthm}
\usepackage{graphicx}
\usepackage{tikz}
\usepackage{float}
\usepackage{booktabs}
\usepackage[margin=1in]{geometry}
\usepackage{microtype}
\usepackage{multirow}

\newcommand{\argmin}{\operatornamewithlimits{arg\,min}}

\usepackage{mathtools}
\usepackage{dsfont}

\renewcommand{\tilde}{\widetilde}
\renewcommand{\hat}{\widehat}

\usepackage[colorlinks,citecolor=blue,urlcolor=blue,linkcolor=red,naturalnames=true]{hyperref}
\usepackage{natbib}

\usepackage{amsmath}
\theoremstyle{plain}
\newtheorem{theorem}{Theorem}
\newtheorem{prop}{Proposition}

\newtheorem{lemma}{Lemma}
\newtheorem{corol}{Corollary}

\newtheorem{example}{Example}

\usepackage{setspace}
\makeatletter
\g@addto@macro\normalsize{%
  \setlength\abovedisplayskip{5pt plus 2pt minus 3pt}%
  \setlength\belowdisplayskip{5pt plus 2pt minus 3pt}%
  \setlength\abovedisplayshortskip{0pt plus 2pt}%
  \setlength\belowdisplayshortskip{3pt plus 2pt minus 2pt}}
\makeatother

\def\spacingset#1{\renewcommand{\baselinestretch}%
{#1}\small\normalsize} \spacingset{1}

\title{\textbf{Angle-based generalized clustering}}
\author{Hyun Jung Koo and Aaron J. Molstad\footnote{amolstad@umn.edu}\\
School of Statistics, University of Minnesota}
\date{}
\begin{document}

\maketitle
\vspace{-20pt}
\begin{abstract}
In many modern clustering applications, scientifically meaningful clusters are characterized by the angle, rather than the Euclidean distance, between observations. Normalizing each observation to the unit sphere and then applying standard Euclidean-distance-based clustering techniques removes the magnitude, but the magnitude often encodes information about how precisely the observation's direction is measured.  
We propose a novel estimation criterion for angle-based clustering that groups observations by angles or relative proportions, while making use of the magnitude information. Our criterion is controlled by a single tuning parameter that can be chosen by hold-out validation.
For the resulting nonconvex optimization problem, we develop a majorize-minimize algorithm that admits simple updates.
Finite-sample error bounds and conditions for exact cluster recovery are established.
We demonstrate our method's performance through simulations and applications to microbiome and hyperspectral imaging data.

\end{abstract}

\doublespacing
\vspace{-10pt}
\section{Introduction}
\label{sec:intro}
Clustering is a foundational task in exploratory data analysis. Convex clustering \citep{pelckmans2005convex} formulates this task as an optimization problem.  Given data $x_1, \dots, x_n$, with each $x_i \in \mathbb{R}^p$, convex clustering solves the optimization problem 
\begin{equation}
\argmin_{v_1,\dots,v_n}\ \sum_{i=1}^n \|x_i - v_i\|_2^2 + \lambda\sum_{i<j}\gamma_{ij}\|v_i-v_j\|_2,
\label{eq:cc-obj}
\end{equation}
where the $\gamma_{ij}\geq0$ are user specified weights and $\lambda \geq 0$ is a tuning parameter. Intuitively, the optimization variable $v_i$ serves as a centroid for observation $i$. 
Because each term $\|v_i - v_j\|_2$ is nondifferentiable when $v_i = v_j$, for $\lambda$ sufficiently large, the solution to \eqref{eq:cc-obj} will satisfy $\hat v_i = \hat v_j$, in which case observations $i$ and $j$ will be assigned to the same cluster (i.e., when their estimated centroids are identical).
Neatly, the solution path (i.e., the solution to \eqref{eq:cc-obj} as a function of $\lambda$) can therefore be viewed as a dendrogram, and determining the number of clusters becomes a matter of selecting $\lambda$, which can be done by hold-out validation \citep{chi2017convex}.

Unlike many classical clustering approaches, convex clustering solves a well-posed optimization problem, so its solution is stable to data perturbations and can be studied statistically. It can also select the number of clusters in an objective, data-driven fashion. See \citet{feng2023review} and \citet{chi2026why} for comprehensive reviews and justifications. Because of these properties, convex clustering has continued to grow in popularity and many generalizations have been developed. In particular, the estimation criterion in \eqref{eq:cc-obj} has been extended to accommodate other loss functions \citep{wang2021integrative}, modified for robustness \citep{sun2025resistant}, and augmented for feature selection \citep{wang2018sparse}.

In \eqref{eq:cc-obj} and many of its generalizations, the estimated centroids $\hat v_i$ and $\hat v_j$ will be similar when $\|x_i - x_j\|_2$ is small. This distance depends on both the magnitudes and the directions of $x_i$ and $x_j$. In some applications, however, clusters are naturally defined by direction alone.
For example, in human microbiome studies, two samples with identical microbial compositions can have substantially different read count vectors because the total number of reads in a sample (i.e., its sequencing depth) varies for technical reasons \citep{xia2023statistical}.
Thus, it is more appropriate to define clusters according to the direction (or composition) of their read count vectors \citep{gloor2017microbiome,arumugam2011enterotypes}. 
Similarly, in hyperspectral imaging, illumination and surface orientation can change the intensity of a pixel's measured spectrum while preserving its shape \citep{bioucas2013hyperspectral,borsoi2021spectral}. Pixels corresponding to the same material (i.e., pixels that should belong to the same cluster) may thus have spectra with similar directions but substantially different magnitudes.

A common resolution is to normalize each observation and then apply Euclidean-distance-based clustering methods \citep{hornik2012spherical}. 
Normalization, however, discards the magnitudes. Although magnitude is not relevant to cluster membership, in the settings we consider, observations with larger magnitudes carry more information about their underlying directions. For example, under a multinomial sampling model for microbiome sequencing data, a sample sequenced at greater depth provides a more precise estimate of microbial composition. Likewise, under an additive measurement noise model for hyperspectral images, the spectrum of a dimly lit pixel determines its direction less precisely than that of a brightly lit pixel.
Normalizing observations and then treating them as equally informative fails to account for these differences in precision. Rarefying (i.e., subsampling each sample to a common read count), often used with sequencing data, removes these differences by discarding data \citep{mcmurdie2014waste}.

In this paper, we propose a new method for angle-based generalized clustering. Unlike the convex clustering criterion \eqref{eq:cc-obj}, our criterion uses a penalty on the angle between the centroids. Our loss is evaluated on the unnormalized observations, so our method makes use of the information in their magnitudes. As in convex clustering, the solution path is indexed by $\lambda$, which we choose by hold-out validation. To cover a wide range of models and applications, we allow for loss functions other than squared error loss, and extend our criterion to cover more general magnitude-agnostic clustering contexts. In addition to developing a unified computational framework, we derive
finite-sample error bounds, and establish conditions under which our criterion recovers the clusters exactly.
\vspace{-10pt}

\section{Methodology}
\label{sec:methodology}

\vspace{-10pt}
\subsection{Angle-based generalized clustering}
\label{sec:angle-penalty}
To address the issues described in the previous section, we propose a clustering criterion that penalizes the angular, rather than Euclidean, distance between observations. In particular, given observations $x_1, \dots, x_n$, we propose to cluster observations by solving an angle-based variation of \eqref{eq:cc-obj}, 
\begin{equation}
\argmin_{v_1, \dots, v_n} ~\frac{1}{2}\sum_{i=1}^n \|v_i - x_i\|_2^2 + \lambda\sum_{i<j}\gamma_{ij}\sqrt{1-\frac{v_i^\top v_j}{\|v_i\|_2\|v_j\|_2}},\label{eq:ABC_criterion}
\end{equation}
where, as before, the $\gamma_{ij}\geq 0$ are user specified weights and $\lambda \geq 0$ is a tuning parameter.  To better understand \eqref{eq:ABC_criterion}, let $\theta_{ij}$ be the angle between $v_i$ and $v_j$ so that $v_i^\top v_j/(\|v_i\|_2\|v_j\|_2)=\cos\theta_{ij}$. Our method assigns  a pair of observations to the same cluster if $\hat{v}_i/\|\hat{v}_i \|_2 =  \hat{v}_j/\| \hat{v}_j\|_2$, where $\hat{v}_1, \dots, \hat{v}_n$ is the solution to \eqref{eq:ABC_criterion}. The criterion \eqref{eq:ABC_criterion} can encourage such solutions because the penalty is nondifferentiable when $\theta_{ij}$ is zero. Therefore, for  a sufficiently large tuning parameter $\lambda$, the solution to \eqref{eq:ABC_criterion} will yield estimates $\hat{v}_i$ such that many $\hat\theta_{ij} = 0$. 
As a consequence, by examining the solution path of \eqref{eq:ABC_criterion}, we can explore various clusterings of the observations according to the angularly distinct $\hat{v}_i$. 

Notice that the penalty in \eqref{eq:ABC_criterion} is $\sqrt{1-\cos\theta_{ij}} = \sqrt{2}|\sin(\theta_{ij}/2)|$, rather than $|\sin\theta_{ij}| = \sqrt{1-\cos^2\theta_{ij}}$. The former is nondifferentiable only when $v_i$ and $v_j$ are parallel ($\theta_{ij}=0$), whereas $|\sin\theta_{ij}|$ is also nondifferentiable when $v_i$ and $v_j$ are antiparallel ($\theta_{ij}=\pi$). 

While \eqref{eq:ABC_criterion} is conceptually well-motivated and can achieve the goal of angle-based clustering, it is a fundamentally challenging optimization problem. The penalty is nonconvex and undefined over points in the feasible set (i.e., any point with $v_i = 0$). Thus, we propose to reparameterize \eqref{eq:ABC_criterion} to solve an equivalent problem and avoid these challenges.  Specifically, we decompose each $v_i = a_i u_i$, with scale $a_i = \|v_i\|_2 \geq 0$ and direction $u_i \in \mathcal S^{p-1}$, where $\mathcal S^{p-1} = \{u \in \mathbb{R}^p : \|u\|_2 = 1\}$ is the unit sphere. We call $a_i$ the scale of the $i$th centroid to distinguish it from the magnitude of the $i$th observation. Under this decomposition, $v_i^\top v_j / \|v_i\|_2 \|v_j\|_2 = u_i^\top u_j$, and consequently, 
$$ \sqrt{1-\frac{v_i^\top v_j}{\|v_i\|_2\|v_j\|_2}} \propto \|u_i - u_j\|_2,$$
assuming that neither $a_i$ nor $a_j$ is zero. 
That is, for any two unit vectors, the angular penalty is proportional to a Euclidean distance. Thus, the problem in \eqref{eq:ABC_criterion} can be recast as 
\begin{gather}\label{eq:cluster-reparam}
\argmin_{(a_i, u_i), i \in [n]}\frac{1}{2}\sum_{i=1}^n \|a_i u_i - x_i\|_2^2 + \frac{\lambda}{\sqrt2}\sum_{i<j}\gamma_{ij}\|u_i-u_j\|_2\\
\text{subject to }~~ u_i \in \mathcal S^{p-1}, a_i \geq 0 \text{ for all } i \in [n].\notag
\end{gather}
For a positive integer $m$, let $[m] = \{1,\dots,m\}$.
While \eqref{eq:cluster-reparam} remains a nonconvex problem, it is well-defined everywhere in its feasible set. 
Moreover, the criterion can be easily minimized with respect to $a_i$. Given a $u_i$, $\hat{a}_i = \max(u_i^\top x_i, 0)$ minimizes \eqref{eq:cluster-reparam} with respect to $a_i$, 
so an equivalent problem is
\begin{equation}\label{eq:profiled_criterion}
\argmin_{u_1, \dots, u_n}\; -\frac{1}{2}\sum_{i=1}^n  (u_i^\top x_i)_+^2  + \frac{\lambda}{\sqrt{2}}\sum_{i<j}\gamma_{ij}\|u_i - u_j\|_2 \quad \text{subject to} \quad u_i \in \mathcal S^{p-1} \text{ for all } i \in [n]
\end{equation}
where $(a)_+ = \max(a, 0)$. Intuitively, we can see that the $u_i$ that minimizes the objective without penalty is simply $x_i/\|x_i\|_2$ (i.e., the $u_i$ such that the angle between $x_i$ and $u_i$ is zero).

\begin{figure}[!t]
  \centering
\includegraphics[width=\textwidth]{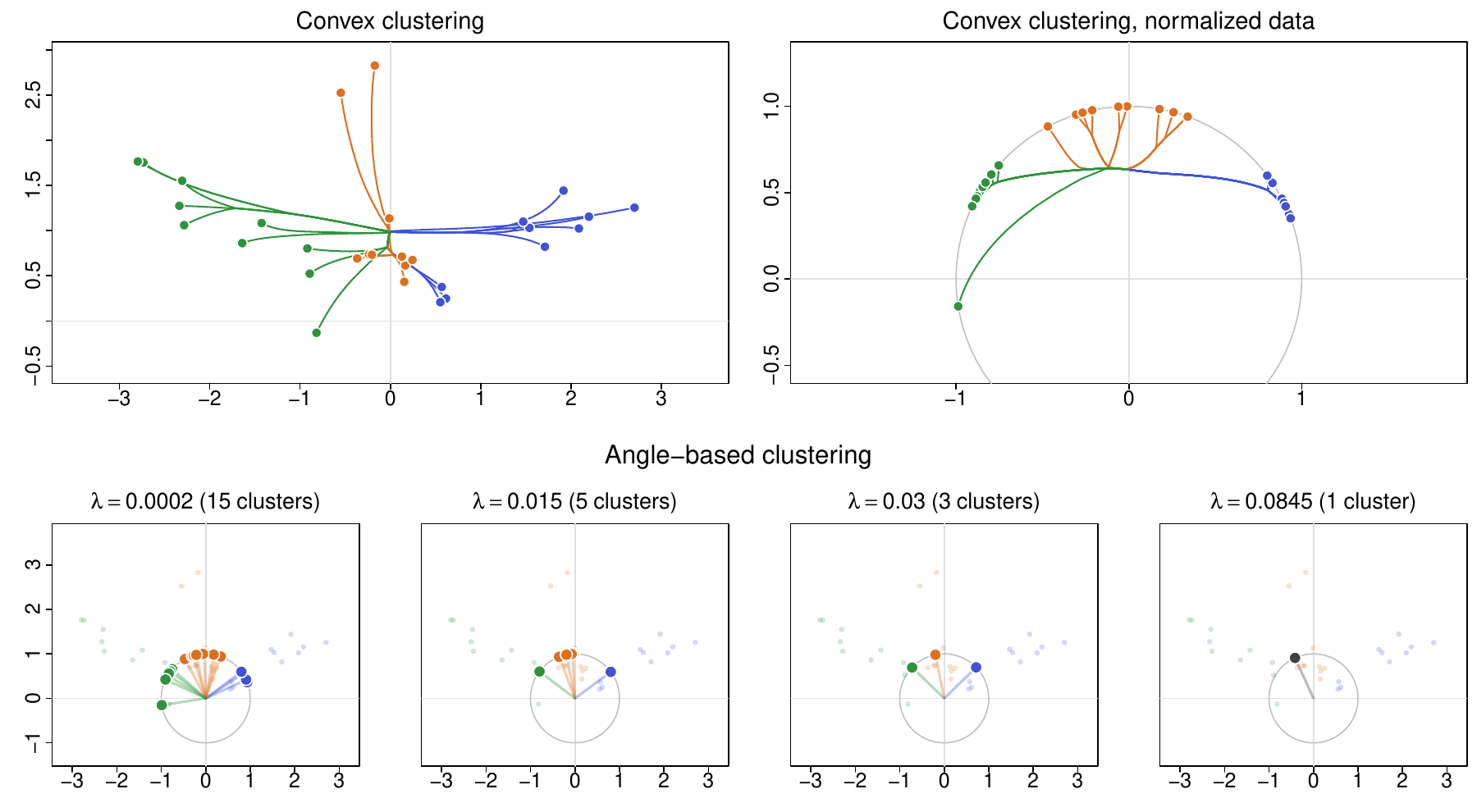}
\caption{Solution paths for convex clustering applied to normalized data, and angle-based clustering on raw data. Data $x_i = r_id_{z_i} + \epsilon_i,$ for each $i \in [30]$, where $d_{z_i}$ are unit directions, $r_i \in [0.5, 3]$ are the lengths, $z_i \in \{1,2,3\}$ are the cluster labels, and $\epsilon_i \sim \mathrm{N}_2(0,\sigma^2I_2)$}\label{eq:ABC-path}
\end{figure}
It is natural to ask why one cannot apply convex clustering to $x_i' = x_i / \|x_i\|_2$, i.e., solve
\begin{equation}\label{eq:cc-normalized}
\argmin_{u_1, \dots, u_n} \frac{1}{2}\sum_{i=1}^n \|u_i - x_i'\|_2^2 + \lambda\sum_{i<j}\gamma_{ij}\|u_i - u_j\|_2.
\end{equation}
One reason is that
\eqref{eq:cc-normalized} ignores the norms $\|x_i\|_2$ (i.e., this information is not used after obtaining $x_i'$), so every observation is
treated as equally informative about centroid directions. As mentioned in the introduction, this is problematic in many motivating applications. 
In addition, the minimizers of
\eqref{eq:cc-normalized} will not, in general, reside on the sphere (Figure \ref{eq:ABC-path}).
As $\lambda$ increases, the fitted $u_i$ are shrunk towards both one another and towards the origin. 
Finally, this approach cannot be applied in more general applications (e.g., see Examples 3 and 4 in Section \ref{sec:motivating_examples}) where our angle-based clustering penalty can be applied.

In order to generalize \eqref{eq:ABC_criterion} to a broader class of problems, for each $i \in [n]$, define the function $f_i:\mathbb{R}^p \to \mathbb{R}$, which is assumed to be convex and differentiable on its domain. In particular, we propose the angle-based generalized clustering criterion
\begin{gather}
\argmin_{(a_i, u_i), i \in [n]} \sum_{i=1}^n f_i(a_i u_i) + \frac{\lambda}{\sqrt2}\sum_{i<j}\gamma_{ij}\|u_i-u_j\|_2 + \frac{\mu}{2}\sum_{i=1}^n a_i^2 \label{eq:general-reparam-full}\\
\text{subject to}~~ \|u_i\|_\ell = 1,\ u_i \in \Theta_f, \text{ and }a_i \geq 0 \text{ for all } i \in [n]. \notag
\end{gather}

The criterion \eqref{eq:general-reparam-full} also generalizes \eqref{eq:cluster-reparam} in three ways other than the loss function. 
First, the ridge term $\frac{\mu}{2}\sum_ia_i^2$, controlled by $\mu \geq 0$, serves to stabilize the hold-out validation procedure discussed in Section \ref{sec:holdout}. We fix $\mu$ at a small value ($10^{-4}$ by default) for reasons discussed there. 
Second, the $\ell$-norm constraint determines how the directions are represented. With $\ell=2$, \eqref{eq:general-reparam-full} clusters observations by angle. With $\ell=1$ and nonnegative $u_i$, each direction is a composition (i.e., $u_i \in \Delta^{p-1}$, where $\Delta^{p-1} = \{u \in \mathbb{R}^p_+ : \|u\|_1 = 1\}$ is the probability simplex), and \eqref{eq:general-reparam-full} clusters observations by relative abundance. 
While the latter no longer corresponds to angle-based clustering, the penalty still encourages fusion among the norm-constrained $u_i$.
Third, the set $\Theta_f$ encodes any constraint that the loss $f_i$ itself requires (e.g., nonnegativity when $f_i$ is a Poisson negative log-likelihood and $a_i u_i$ is its mean). 
When $f_i$ requires no constraint, $\Theta_f=\mathbb R^p$. 

\vspace{-10pt}
\subsection{Motivating examples}\label{sec:motivating_examples}

\begin{example}[Clustering hyperspectral imaging data]
In hyperspectral imaging, the data are the $p$-dimensional reflectance spectra of pixels. The spectrum of a pixel can be decomposed into the spectrum of its material and a magnitude that depends on illumination, surface slope, and shading. When the goal is to cluster pixels by their material, the cluster-defining information is the shape of the spectrum. Two pixels of the same material therefore share a direction but can differ in magnitude. For this application, letting $x_i$ be the reflectance spectrum of pixel $i$, we take $f_i(v)=\frac{1}{2}\|v-x_i\|_2^2$ and $\ell=2$, so the feasible set is the unit sphere. Consequently, angle-based clustering of the $u_i$ groups pixels of the same material. We study this application in Section \ref{sec:pavia}. \smallskip
\end{example}

Clustering hyperspectral imaging data is a long-standing problem in the remote sensing literature \citep{ghamisi2017advances,zhai2021hyperspectral}. Existing clustering methods typically compare spectra using the angle between them \citep{kruse1993spectral}. However, these methods discard the magnitude, which can be informative about how precisely the underlying direction is measured.

\begin{example}[Clustering 16S rRNA sequencing data] In human microbiome studies, 16S rRNA sequencing quantifies the abundance of $p$ microbial taxa in each sample. The data are counts of the reads attributed to each taxon, i.e., $x_{ik}$ is the count of taxon $k$ in sample $i$. The total number of reads, known as the sequencing depth, is an experimental artifact, so when the goal is to cluster samples, the object of interest is the relative abundance of microbial taxa. Assuming a multinomial sampling model for the count vector $x_i$, we take $f_i(v)=\sum_{k=1}^p\{v_k-x_{ik}\log v_k\}$ (i.e., the Poisson negative log-likelihood up to a constant) with $\ell=1$ and $\Theta_f=\mathbb R^p_+$. The nonnegativity constraint is needed because a Poisson mean cannot be negative. Clustering the $u_i$ groups samples with similar microbial compositions.  We study this application in Section \ref{sec:microbiome}.
\end{example}

Unlike Example 1, in Example 2 it is natural to use an $\ell = 1$ constraint since the consequent directions $u_i$ represent relative abundances and the scale $a_i$ represents the sequencing depth. We use the Poisson negative log-likelihood as the loss function as it gives the same direction as a multinomial model for $x_i$. 

\begin{example}[Transfer learning for linear regression] In a regression context with $n$ populations, population $i$ has its own response $y_{(i)} \in\mathbb R^{n_i}$ and design matrix $X_{(i)} \in\mathbb R^{n_i\times p}$, with $Y_{(i)} = X_{(i)}v_i + \mathcal{E}_{(i)}$, where $\mathcal{E}_{(i)}$ is an error vector. For example, in a cross-ancestry genetics study of blood lipid traits, $y_{(i)}$ is the LDL cholesterol of $n_i$ individuals from the $i$th ancestral group and the rows of $X_{(i)}$ are their corresponding SNP genotypes \citep{molstad2024heterogeneity}. The coefficients of related populations are assumed to have similar (or identical) directions while their overall magnitudes vary. In this context, we take $f_i(v)=\frac{1}{2}\|y_{(i)}- X_{(i)} v\|_2^2$, $\ell=2$ and $\Theta_f=\mathbb R^p$. 
\end{example}

Many statistical transfer learning methods borrow information from related populations through a distance between target and source parameters. Previous work includes methods for multi-task learning \citep{duan2023adaptive} and for high-dimensional (generalized) linear models \citep{li2022transfer,tian2023transfer}. These approaches can be inappropriate when parameters agree in direction but differ in magnitude. Example 3 is closely related to the problem of angle-based transfer learning studied in \citet{gu2025robust}. They mention a criterion like \eqref{eq:ABC_criterion}, but focus on settings where all but one of the $u_i$ are fixed. Along separate lines, \citet{molstad2024heterogeneity} implicitly assume that the magnitudes of the $v_i$ differ, and attempt to account for this by penalizing normalized variations thereof. 

\begin{example}[Deconvolution and domain detection in spot-based spatial transcriptomics] In spot-based spatial transcriptomics, we measure aggregate gene expression over all cells (of $p$ distinct types) in $n$ spatial locations (known as spots). Deconvolution is the task of estimating the cell type composition of each spot. The total number of reads in a spot, however, is determined by the number of cells, the size of the cells, and experimental artifacts.  Thus, similar to Example 2, the depth is a property of the assay and the object of interest is the composition. Here, let $y_{(i)} \in \mathbb{R}^G$ be the vector of read counts for $G$ genes in spot $i$. Let $B \in \mathbb{R}^{G \times p}$ be the matrix of average expression of each gene in $p$ distinct cell types (typically obtained from a separate study). We assume that $Y_{(i)k} \sim {\rm Poisson}(B_{k\cdot}^\top v_i)$ independently across $i$ and $k$, and use \eqref{eq:general-reparam-full} with Poisson negative log-likelihood, $\ell=1$, and $\Theta_f=\mathbb R_+^p$. Thus, $u_i$ can be interpreted as the cell-type proportion of spot $i$, so clustering the $u_i$ identifies spots with identical underlying cell type proportions (i.e., ``spatial domains'').
\end{example}
Example 4 is studied in \citet{koo2025unified}, who develop a specialized algorithm for this case. In the present work, we use a fundamentally different computational approach, and situate this clustering method in a more general class of estimators \eqref{eq:general-reparam-full}. 

\vspace{-10pt}
\subsection{Existing methods}
\label{sec:motivation}
With all of the scales $a_i$ held fixed and equal, \eqref{eq:cluster-reparam} has the same form as the $\ell_2$-fusion convex clustering objective of 
\citet{chi2015} and \citet{tanwitten2015}, with the exception that the centroids are constrained to the unit sphere. Convex clustering methods have been extended in several directions that matter here. 
\citet{chi2017convex} cluster both rows and columns (convex biclustering) and \citet{wang2021integrative} replace the squared Euclidean loss by other losses, including deviances of exponential-family distributions. 
There, the cluster centroid $u_i$ is the row's mean itself, with no row-specific scale or offset. Rows with the same direction but different scales will likely have different centroids and are not encouraged to cluster.
Our reparametrization targets this case. The penalty acts on the directions $u_i$, the scale $a_i$ enters through the loss. Consequently, a row with a larger scale gives a more precise estimate of its direction and so has more influence on it.
Our Poisson loss in Example 2 is equivalent to the Poisson deviance evaluated at $v_i=a_iu_i$, so if $a_i$ are fixed and equal then the two coincide up to the constraint on $u_i$.

Several methods exist to cluster directions directly. For a given number of clusters $K$, spherical $k$-means \citep{dhillon2001concept} assigns each observation a cluster $z_i\in\{1,\dots,K\}$ and each cluster $m \in \{1,\dots,K\}$ a unit-norm center $\nu_m\in\mathbb R^p$, $\|\nu_m\|_2=1$ by solving $\min_{z_1,\dots,z_n,\ \nu_1,\dots,\nu_K}\ \sum_{i=1}^n\{1-x_i^\top\nu_{z_i}/\|x_i\|_2\}$ subject to $\|\nu_m\|_2=1$. Mixtures of von Mises--Fisher distributions \citep{banerjee2005clustering} model each normalized row as drawn from one of $K$ densities on the sphere, with a concentration parameter for each component.
Both discard the scale and require the number of clusters in advance and give a separate partition for each $K$ rather than a nested path. For compositional data, log-ratio transformations such as the centered log-ratio (CLR) \citep{aitchison1982statistical} are often applied prior to clustering, but they require a pseudo-count for zeros and discard the total count. Such an approach, with the isometric log-ratio transformation, was used in conjunction with a generalization of the convex clustering criterion in \citet{wang2021convex}. 
For microbiome studies, clustering by composition has been studied extensively. The Dirichlet-multinomial mixture model is a common approach to clustering microbiome data \citep{holmes2012dirichlet} as well as distance-based methods (e.g., hierarchical clustering) using the Aitchison distance \citep{aitchison2000logratio}. 
When comparing different approaches on several microbiome datasets, \citet{shi2022performance} showed that Aitchison distance-based methods and the Dirichlet-multinomial mixture can fail.

\vspace{-10pt}
\section{Computation}
\label{sec:computation}

\vspace{-10pt}
\subsection{Overview}
\label{subsec:computation_overview}

Let $F_{\lambda,\mu}(a,U)$ denote the objective in \eqref{eq:general-reparam-full}, i.e., 
\begin{equation}
  F_{\lambda,\mu}(a,U) = \sum_{i=1}^n f_i(a_iu_i) + \frac{\lambda}{\sqrt2}\sum_{i<j}\gamma_{ij}\|u_i-u_j\|_2 + \frac{\mu}{2}\sum_{i=1}^n a_i^2.
  \label{eq:F-computation}
\end{equation}
For simplicity, we will refer to $F_{\lambda,\mu}$ as $F$. 
As mentioned, $F$ is nondifferentiable when $u_i = u_j$ for any pair $(i,j)$ such that $\gamma_{ij} > 0$. Typically, nonsmooth parts of composite objective functions are handled with splitting algorithms (e.g., \citet{chi2015}), but here, the additional norm constraints on the $u_i$ pose further challenges. 
We therefore work with a smooth approximation to $F$ that allows us to develop an efficient algorithm to approximate the solution to a desired accuracy. For a user-specified $\varepsilon>0$ define
\begin{equation}
  F^{\varepsilon}_{\lambda,\mu}(a,U) = \sum_{i=1}^n f_i(a_iu_i) + \frac{\lambda}{\sqrt2}\sum_{i<j}\gamma_{ij}\left(\|u_i-u_j\|_2^2 + 2\varepsilon^2\right)^{1/2} + \frac{\mu}{2}\sum_{i=1}^n a_i^2,
  \label{eq:smoothed-obj}
\end{equation}
which, for simplicity, we will write as $F^\varepsilon$. The addition of $2\varepsilon^2$ in our penalty term makes it differentiable when $u_i = u_j$ \citep{hunter2005variable,nesterov2005smooth} and it is straightforward to check that 
for every feasible $(a,U)$, we have $
  0 \leq F^{\varepsilon}(a,U) - F(a,U) \leq \lambda\varepsilon\sum_{i<j}\gamma_{ij}.$
Note that this gap is uniform in $(a,U)$ including at the minimizers of $F$ and $F^\varepsilon$.
In particular, if $(a^\varepsilon,U^\varepsilon)$ minimizes $F^\varepsilon$ and $(a^\star,U^\star)$ minimizes $F$ over the feasible set, then $F(a^\varepsilon,U^\varepsilon)\leq F^\varepsilon(a^\varepsilon,U^\varepsilon)\leq F^\varepsilon(a^\star,U^\star)\leq F(a^\star,U^\star)+\lambda\varepsilon\sum\gamma_{ij}$, so
$
  0 \leq F(a^\varepsilon,U^\varepsilon) - F(a^\star,U^\star) \leq \lambda\varepsilon\sum_{i<j}\gamma_{ij}.
$
Choosing $\varepsilon$ small therefore makes the approximation error negligible. 
However, because $\varepsilon>0$, the smooth solution does not, in general, result in exact fusion at the solution. Following previous works on convex clustering \citep[e.g., see Section 1 of ][]{sun2021convex}, we therefore fuse the final iterates based on a thresholding rule (see Section~\ref{sec:hard-clustering}).

We minimize $F^\varepsilon$ by block coordinate descent over the directions $u_i$ and the scales $a_i$. Given initial values $(a^{(0)},U^{(0)})$, we obtain iteration $t+1$ using
\begin{align}
  \hspace{20pt}U^{(t+1)} & \approx \argmin_{U} F^{\varepsilon}(a^{(t)},U) ~~~&\text{ subject to }&\|u_i\|_\ell = 1,\ u_i\in\Theta_f \text{ for all } i \in [n], \label{eq:U_update_exact}\\
  \hspace{20pt}a^{(t+1)} &= \argmin_{a} F^{\varepsilon}(a,U^{(t+1)}) ~~~&\text{ subject to }&a_i \geq 0 \text{ for all } i \in [n]. \notag
\end{align}
The scale update is simple because $F^\varepsilon$ is separable across the $a_i$. The direction update is more difficult because of the norm constraint and because the penalty couples many $u_i$. We solve the $U$ update approximately using a majorize-minimize approach that ensures the objective function is monotonically decreasing, which we outline in the next subsection. 

With $U$ fixed, the optimization problem updating the $a_i$ separates across $i$ into the univariate convex problem $\argmin_{a_i \geq 0} f_i(a_iu_i)+\frac{\mu}{2}a_i^2$. Under Example 1, $\|u_i\|_2=1$ gives $f_i(a_iu_i) = \frac{1}{2}\|x_i - a_i u_i\|_2^2 =\frac12a_i^2-a_ix_i^\top u_i+\frac12\|x_i\|_2^2$, so it is easy to verify that
\begin{equation}
  \hat a_i = \frac{(x_i^\top u_i)_+}{1+\mu}.
  \label{eq:a-update-ex1}
\end{equation}
For certain variations of our estimator, the $a_i$ can be profiled out entirely, in which case, we need only use \eqref{eq:U_update_exact} once. 
In Example 2, for instance, $u_i$ lies on the simplex, so $\sum_ka_iu_{ik}=a_i$. With $N_i=\sum_kx_{ik}$ the row total, $f_i(a_iu_i)=a_i-N_i\log a_i-\sum_kx_{ik}\log u_{ik}$, and setting the derivative $1-N_i/a_i+\mu a_i$ to zero gives the positive root of $\mu a_i^2+a_i-N_i=0$,
\begin{equation}
  \hat a_i = \frac{\sqrt{1+4\mu N_i}-1}{2\mu}, \qquad \hat a_i = N_i \ \text{ when } \mu=0.
  \label{eq:a-update-ex2}
\end{equation}
With $\ell=1$, the problem with respect to $U$ is convex and thus the global minimizer of $F^\varepsilon$ can be obtained by solving \eqref{eq:U_update_exact} once with $a_i^{(t)}$ fixed at its minimizer for each $i$. If $\ell = 2$ in Example 2, however, such a simplification does not occur. 

Note that although the scale can be profiled out in Example 2, this does not mean it is ignored (one of the pitfalls of existing approaches discussed in the introduction). To see this, let $\tilde x_i = x_i/N_i$ denote the observed composition of the $i$th sample. Because $\sum_k u_{ik} = 1$, for any $a_i > 0$,
$f_i(a_i u_i) = a_i - \sum_{k=1}^p x_{ik}\log(a_i u_{ik}) = N_i\sum_{k=1}^p \tilde x_{ik}\log(\tilde x_{ik}/u_{ik}) + c_i,$
where $c_i$ does not depend on $u_i$. Thus, the sum on the right-hand side is the Kullback--Leibler divergence of $u_i$ from $\tilde x_i$, so the $i$th sample's contribution to the loss is this divergence times its sequencing depth $N_i$. 
Intuitively, this reveals that samples sequenced at greater depth will have a more influential role in the overall loss function (i.e., will be less influenced by the penalty than a sample with smaller depth). For example, if one $N_i$ were very large relative to all others, the corresponding estimate $\hat{u}_i$ will be very close to $\tilde x_i$, even if $\lambda$ is chosen very large. 

\vspace{-10pt}
\subsection{Direction updates}
\label{sec:direction-update}

With $a$ fixed at $a^{(t)}$, the smoothed penalty in \eqref{eq:smoothed-obj} still couples every pair of directions with $\gamma_{ij} > 0$ through a square root, so $F^\varepsilon(a^{(t)},\cdot)$ has no closed-form minimizer in general. We resolve this using a scheme exploiting the majorize-minimize principle \citep{lange2016mm,hunter2004tutorial,sun2016majorization,lange2000optimization}. Note that for any $s\geq0$ and $d>0$, the arithmetic-geometric mean inequality gives $s^{1/2}\leq s/(2d)+d/2$, with equality at $s=d^2$. 
This quadratic majorization of the square root has been used in \citet{schlossmacher1973iterative} in an iteratively reweighted least squares setting.
We apply this inequality with $s_{ij}=\|u_i-u_j\|_2^2+2\varepsilon^2$, $d_{ij}^{(t)} = \bigl(\|u_i^{(t)}-u_j^{(t)}\|_2^2+2\varepsilon^2\bigr)^{1/2}$, and $\tilde\gamma_{ij}^{(t)} = \gamma_{ij}/d_{ij}^{(t)}$, implying that 
$$ \gamma_{ij}\sqrt{\|u_i-u_j\|_2^2+2\varepsilon^2} \leq \frac{\gamma_{ij}(\|u_i-u_j\|_2^2+2\varepsilon^2)}{2d_{ij}^{(t)}} + \frac{\gamma_{ij}d_{ij}^{(t)}}{2} = \frac{\tilde{\gamma}_{ij}^{(t)}}{2}\|u_i - u_j\|_2^2 + {\rm constants}$$
with equality at $(u_i,u_j)=(u_i^{(t)},u_j^{(t)})$. Summing over all pairs $(i,j)$ gives the surrogate
\begin{equation}
  M^{(t)}(U) = \sum_{i=1}^n f_i(a_i^{(t)}u_i) + \frac{\lambda}{2\sqrt2}\sum_{i < j}\tilde\gamma_{ij}^{(t)}\|u_i-u_j\|_2^2 + {\rm constants},
  \label{eq:full-surrogate}
\end{equation}
By construction $M^{(t)}(U)\geq F^\varepsilon(a^{(t)},U)$ for every feasible $U$, with equality at $U=U^{(t)}$. The function $M^{(t)}$ is thus a valid majorizer of $F^\varepsilon$ at $U^{(t)}$. If we took $U^{(t+1)}$ to be a minimizer of $M^{(t)}$ subject to the constraints in \eqref{eq:U_update_exact}, we would be ensured that $ F^\varepsilon(a^{(t)},U^{(t+1)}) \leq F^\varepsilon(a^{(t)},U^{(t)})$ by the majorize-minimize principle. However, this minimization is still difficult in general, due to the constraints on the $u_i$. When $\ell=2$ and $\Theta_f=\mathbb{R}^p$, we have $\|u_i-u_j\|_2^2=2-2u_i^\top u_j$ on the sphere, so the squared norms are constants and only the cross terms $-2u_i^\top u_j$ remain. Each $u_i^\top u_j$ is bilinear, so the joint problem is a nonconvex quadratic on the sphere with no closed-form solution. However, with all but one row fixed, the surrogate problem is linear in the remaining direction. When $\ell=1$ and $\Theta_f=\mathbb R^p_+$, the surrogate is convex, but still has no closed-form joint minimizer. In both cases, fixing all rows but one gives a problem we can solve in (essentially) closed form for Examples 1 and 2. 

To avoid the challenges described in the previous paragraph, we instead cycle through each $i \in [n]$, updating $u_i$ with every other direction held fixed. Let $\mathcal N(i)=\{j:\gamma_{ij}>0\}$ and let $\bar u_j$ denote the current value of direction $j$, so $\bar u_j=u_j^{(t+1)}$ for $j<i$ and $\bar u_j=u_j^{(t)}$ for $j>i$. The terms of $M^{(t)}$ that involve $u_i$ are, up to a constant,
\begin{equation}
  Q_i^{(t)}(u_i) = f_i(a_i^{(t)}u_i) + \frac{\kappa_i^{(t)}}{2}\|u_i\|_2^2 - u_i^\top b_i^{(t)}, \quad \kappa_i^{(t)}=\frac{\lambda}{\sqrt2}\sum_{j\in\mathcal N(i)}\tilde\gamma_{ij}^{(t)}, \quad b_i^{(t)}=\frac{\lambda}{\sqrt2}\sum_{j\in\mathcal N(i)}\tilde\gamma_{ij}^{(t)}\bar u_j.
  \label{eq:block-surrogate}
\end{equation}
Each block update minimizes $Q_i$, i.e., we set $
u_{i}^{(t+1)} = \argmin_{u_i \in \Theta_f:\, \|u_i\|_\ell = 1} Q_i^{(t)}(u_i),$
while keeping all other variable blocks $u_j$ for $j \neq i$ held fixed. Notice that if we 
define $U^{(t,i)} = (u_1^{(t+1)}, \dots, u_{i-1}^{(t+1)}, u_i^{(t)}, \dots, u_n^{(t)})^\top$ and $U^{(t+1,i)} = (u_1^{(t+1)}, \dots, u_i^{(t+1)}, u_{i+1}^{(t)}\dots, u_n^{(t)})^\top$, it follows that $M^{(t)}(U^{(t+1,i)})\leq M^{(t)}(U^{(t,i)})$ for $i \in [n]$. Taking $U^{(t+1)} = U^{(t+1, n)}$ and chaining these inequalities, we can see that this scheme ensures $
  F^{\varepsilon}(a^{(t)},U^{(t+1)}) \leq M^{(t)}(U^{(t+1)}) \leq M^{(t)}(U^{(t)}) = F^{\varepsilon}(a^{(t)},U^{(t)})$ 
by the majorize-minimize principle. 
Together with the exact scale update, $F^\varepsilon(a^{(t+1)},U^{(t+1)})\leq F^\varepsilon(a^{(t)},U^{(t)})$, so $F^\varepsilon$ does not increase at every outer iteration.

Obtaining $u_{i}^{(t+1)}$ is often straightforward. Under Example 1,   $\|u_i\|_2^2=1$, so the quadratic term in \eqref{eq:block-surrogate} is constant. The block problem is to minimize $-(a_i^{(t)}x_i+b_i^{(t)})^\top u_i$ over $u_i \in \mathcal S^{p-1}$. The constrained minimizer, and new iterate, is given by
\begin{equation}
  u_i^{(t+1)} = \frac{a_i^{(t)}x_i + b_i^{(t)}}{\|a_i^{(t)}x_i + b_i^{(t)}\|_2}.
  \label{eq:cluster-dir}
\end{equation}

Under Example 2, $u_i \in \Delta^{p-1}$, so the quadratic term $\|u_i\|_2^2$ in \eqref{eq:block-surrogate} varies. With the Poisson negative log-likelihood, the block problem is
\begin{equation}
  \min_{u\in\Delta^{p-1}} \ \sum_{k=1}^p\bigl(a_iu_k - x_{ik}\log u_k\bigr) + \frac{\kappa^{(t)}_i}{2}\|u\|_2^2 - u^\top b_i^{(t)}.
  \label{eq:simplex-block}
\end{equation}
The objective in \eqref{eq:simplex-block} is strictly convex, and the following provides its minimizer. We state this result in a general form because another algorithm's steps (Section~\ref{sec:holdout}) depend on it. 
\begin{prop}[Simplex block]
\label{prop:simplex-block}
Let $\kappa>0$, $\alpha\in \mathbb{R}^p$, $b\in\mathbb R^p$, and $x\in\mathbb R^p_+$. Define
$h(u)=\sum_{k=1}^p\{(\alpha_k-b_k)u_k-x_k\log u_k\}+\frac\kappa2\|u\|_2^2,$
with $0\log0=0$ and $h(u)=+\infty$ when $u_k=0$ for some $k$ with $x_k>0$. Then $h$ has a unique minimizer $u^\star$ over $\Delta^{p-1}$, with $k$th component
\begin{equation}
  u_k^\star=\frac{\sqrt{(\alpha_k-b_k+\nu^\star)^2+4\kappa x_k}-(\alpha_k-b_k+\nu^\star)}{2\kappa},\qquad k \in [p],
  \label{eq:prop-simplex-uk}
\end{equation}
where $\nu^\star \in\mathbb{R}$ uniquely satisfies  $\sum_{k=1}^p u_k^\star=1$.
\end{prop}

The block problem \eqref{eq:simplex-block} is the case $\alpha_k=a_i^{(t)}$ for every $k$, $x=x_i$, $\kappa=\kappa_i^{(t)}$ and $b=b_i^{(t)}$. The weight $\kappa_i^{(t)}$ is positive whenever $\gamma_{ij} > 0$ for some $j$ and $\lambda>0$.  The root $\nu^\star$ can be found by bisection search on $[\nu_0,\nu_1]$ with $\nu_0=\min_k(b_k-\alpha_k)-\kappa$ and $\nu_1=\max_k(b_k-\alpha_k)+\sum_kx_k$. The complete procedure is given in Algorithm~1 of the Supplementary Material.

\vspace{-10pt}
\section{Practical considerations}
\vspace{-10pt}
\subsection{Hold-out validation and its computation}
\label{sec:holdout}
We select the tuning parameter $\lambda$ using element-wise hold-out validation. This is one of the widely used approaches in convex clustering and its generalizations \citep[e.g., see ][]{chi2017convex,wang2021supervised}. Hold-out validation can be used when $f_i(a_iu_i; x_{i}) = \sum_{k=1}^p f_{ik}(a_i u_{ik}; x_{ik})$ where $f_{ik}: \mathbb{R} \to \mathbb{R}$ for each $k \in [p]$. 
Specifically, for replicates $r \in [R]$ with $R \geq 2$, every entry $x_{ik}$ of the data matrix $(x_1, \dots, x_n)^\top$ is withheld independently with probability $\rho$. Let $\Omega_r$ be the observed entries in replicate $r$ and $O_i$ the observed coordinates of row $i$. We fit replicate $r$ at the rescaled tuning parameter $\lambda_r=\lambda|\Omega_r|/(np)$, rescaled ridge parameter $\mu_r=\mu|\Omega_r|/(np)$, and replicate $r$ minimizes
\begin{equation}
  F^{\varepsilon}_{\Omega_r}(a,U) = \sum_{i=1}^n \sum_{k\in O_i} f_{ik}(a_iu_{ik}; x_{ik}) + \frac{\mu_r}{2}\sum_{i=1}^n a_i^2 + \lambda_r \sum_{i<j}\gamma^{\Omega_r}_{ij}(\tfrac12\|u_i-u_j\|_2^2+\varepsilon^2)^{1/2},
  \label{eq:holdout-general-obj}
\end{equation}
subject to the same constraints as \eqref{eq:general-reparam-full}.
A component of $U$ corresponding to a withheld coordinate affects \eqref{eq:holdout-general-obj} only through the penalty and the constraint. We also found that reconstructing each replicate's weights from the non-withheld data led to better performance in general, hence \eqref{eq:holdout-general-obj} uses $\gamma^{\Omega_r}_{ij}$. 

Given a minimizer of $F^{\varepsilon}_{\Omega_r}(a,U)$ at candidate tuning parameter $\lambda$, say $(\tilde{a}^{\lambda, r}, \tilde{U}^{\lambda, r})$, we evaluate tuning parameters using scores
$S_r(\lambda) = {(np-|\Omega_r|)^{-1}}\sum_{i=1}^n \sum_{k=1}^p f_{ik}(\tilde{a}^{\lambda, r}_i \tilde{u}^{\lambda, r}_{ik};\, x_{ik}) \mathbf{1}(k \not\in O_i),$
and select the tuning parameter value to use as $\argmin_{\lambda \in \Lambda} \sum_{r=1}^R S_r(\lambda)$, where $\Lambda$ is the user-specified set of candidate tuning parameters. 

To minimize \eqref{eq:holdout-general-obj} we follow a similar approach as in the previous section, using a block coordinate descent algorithm with $F^{\varepsilon}_{\Omega_r}$ in place of $F^{\varepsilon}$.

Under Example 1, the minimizer with respect to $a_i$ is given by $(\sum_{k \in O_i}x_{ik}u_{ik})_+/(\sum_{k\in O_i}(u_{ik}^2) + \mu_r)$. Notably, when $\mu=0$, nothing prevents $a_i$ from becoming very large when $\sum_{k\in O_i}(u_{ik}^2)$ is very small. This can happen because the constraint $\|u_i\|_2 = 1$  can allow all the mass of $u_i$ to reside on held-out components.  Thus, for Example 1, we suggest always taking $\mu > 0$. A small value works well, since $\mu_r$ has a negligible effect on $a_i$ (unless $\sum_{k\in O_i}u_{ik}^2$ is itself small). Moreover, on the full data, substituting \eqref{eq:a-update-ex1} shows that $F^{\varepsilon}_{\lambda,\mu}$ and $F^{\varepsilon}_{\lambda(1+\mu),0}$ have the same minimizers in $U$, so only $\lambda$ needs to be tuned.
Under Example 2, even when $\mu = 0$, the update for $a_i$ now depends on the $u_i$. In particular, the update is given by $a_i = \sum_{k\in O_i}x_{ik}/\sum_{k\in O_i}u_{ik}$, which is the observed count divided by the share of $u_i$ on the observed coordinates. As in Example 1, this can explode when the share is small. With $\mu_r>0$, the update is instead the positive root of $\mu_ra_i^2+a_i\sum_{k\in O_i}u_{ik}-\sum_{k\in O_i}x_{ik}=0$, which is bounded.

To compute the $U$ update, we majorize $F^{\varepsilon}_{\Omega_r}(a,U)$ by majorizing the penalty, then updating one row of $u_i$ at a time. Using the same series of arguments as in the previous section, the update for one $u_i$ is 
\begin{equation}
  u_i^{(t+1)}=\argmin_{u_i\in\Theta_f:\,\|u_i\|_\ell=1} \ \sum_{k\in O_i} f_{ik}(a_i^{(t)}u_{ik};\,x_{ik}) + \frac{\kappa_i^{(t)}}{2}\|u_i\|_2^2 - u_i^\top b_i^{(t)},
  \label{eq:holdout-general-block}
\end{equation}
where $\kappa^{(t)}_i = \frac{\lambda_r}{\sqrt2}\sum_{j\in\mathcal N(i)}\tilde\gamma_{ij}^{(t)}$ and $b^{(t)}_i = \frac{\lambda_r}{\sqrt2}\sum_{j\in\mathcal N(i)}\tilde\gamma_{ij}^{(t)}\bar u_j$ and $\mathcal N(i)$ is the neighbors of $i$ for the $r$th hold-out replicate.
After a bit of algebra and dropping constants, we can see that under Example 1, the above is equivalent to
\begin{equation}
  \min_{u\in\mathcal S^{p-1}} \ \tfrac12(a_i^{(t)})^2\|P_{O_i}u\|_2^2 - u^\top (a_i^{(t)}P_{O_i}x_i + b_i^{(t)}),
  \label{eq:holdout-block}
\end{equation}
with $P_{O_i}$ the projection onto the observed entries of row $i$. Unlike the full-data update \eqref{eq:cluster-dir}, the quadratic term in \eqref{eq:holdout-block} is not constant. The following proposition provides the minimizer. 
\begin{prop}[Hold-out sphere block]
\label{prop:holdout-sphere}
Let $a\geq0$, $c\in\mathbb R^p$ and $O\subseteq\{1,\ldots,p\}$. Let $d_k=a^2\mathbf 1\{k\in O\}$, $d_{\min}=\min_kd_k$, and
  $q(u)=\tfrac12\sum_{k=1}^pd_ku_k^2-u^\top c.$
If $c_k\neq0$ for some $k$ with $d_k=d_{\min}$, then $q$ has a unique minimizer $u^\star$ over $\mathcal S^{p-1}$, with $k$th component
$
  u_k^\star=c_k/(d_k+\nu^\star),$ for each $ k\in [p],$
where $\nu^\star$ is the unique solution in $(-d_{\min},\infty)$ of $\sum_{k=1}^pc_k^2/(d_k+\nu)^2=1$.
\end{prop}

The proposition is applied with $a=a_i^{(t)}$, $O=O_i$ and $c=a_i^{(t)}P_{O_i}x_i+b_i$. It reveals that $u_k=c_k/\{(a_i^{(t)})^2+\nu^\star\}$ on observed coordinates and $u_k=c_k/\nu^\star$ on held-out coordinates, with $\nu^\star>0$ when row $i$ has a withheld coordinate.

Next, we discuss the direction update under Example 2. The direction-wise update is a special case of Proposition~\ref{prop:simplex-block}.

\begin{corol}[Poisson blockwise update under hold-out]
\label{cor:holdout-poisson}
Let $\kappa_i>0$ and let $O_i$ be the observed coordinates of row $i$. The direction block \eqref{eq:holdout-general-block} for Example 2 is the function $h$ of Proposition~\ref{prop:simplex-block} with $\kappa=\kappa_i$, $b=b_i$, $\alpha_k=a_i \mathbf 1\{k\in O_i\}$ and $x_k$ replaced by $x_{ik}\mathbf 1\{k\in O_i\}$. Its unique minimizer is therefore given by \eqref{eq:prop-simplex-uk}. In particular, the minimizer has $k$th component $u_k^\star=(b_{ik}-\nu^\star)_+/\kappa_i$ for every withheld $k\notin O_i$.
\end{corol}

\vspace{-10pt}
\subsection{Cluster extraction}
\label{sec:hard-clustering}

Our nonsmooth penalty encourages exact fusion of fitted directions. However, we solve the optimization problem by smoothing the penalty, which generally yields solutions with approximate rather than exact fusion.
We therefore extract the clusters by hard thresholding the fitted directions. For each $\lambda$ on the solution path, we compute $\hat d_{ij}=\|\hat u_i-\hat u_j\|_2$ of every pair $(i,j)$ with $\gamma_{ij}>0$. 
We define clusters as the connected components of the graph with edge set $\{(i,j): \gamma_{ij}>0,\ \hat d_{ij}<\tau\}$, where $\tau$ is the tolerance determined by $\hat d_{ij}$. As default, after sorting $\hat d_{ij}$, we compute the successive differences of the sorted $\hat d_{ij}$ and look for the largest gap and use the midpoint as $\tau$. In applications where this approach may not work well (e.g., when all gaps are roughly equivalent), we recommend treating $\tau$ as a separate tuning parameter, or selecting it based on prior domain knowledge (e.g., see Section \ref{sec:pavia}).

\vspace{-10pt}
\subsection{Weight construction}
\label{sec:weight-construction}
We use sparse weights similar to those in convex clustering \citep{chi2015,chi2017convex}, so that the penalty involves only pairs of observations that are more likely to be fused.
As clusters are defined by direction, we measure similarity on the normalized observations $\tilde x_i=x_i/\|x_i\|_\ell$. 
Let $d_{ij}=\|\tilde x_i-\tilde x_j\|_2$, let $\mathcal N_k(i)$ be the set of indices of the $k$ nearest neighbors of observation $i$ (using the $d_{ij}$ as the distance), and let $\sigma_i$ be the distance from $\tilde x_i$ to its $k_\sigma$th nearest neighbor. We set
$\gamma_{ij}=\mathbf{1}\{j\in\mathcal N_k(i)\ \text{or}\ i\in\mathcal N_k(j)\}\, \exp(-{d_{ij}^2}/(2\sigma_i\sigma_j)),$ which is a $k$-nearest-neighbor graph with Gaussian kernel weights whose bandwidth adapts to the local density of the data \citep{zelnik2004self}. 
Two observations can be fused only if there exists a connected path of positive weights between them. The resulting weight graph contains $O(nk)$ edges, which makes each iteration of the algorithm cost $O(nkp)$ rather than $O(n^2p)$. We use $k=k_\sigma=5$ throughout.

\vspace{-10pt}
\section{Statistical properties}
\label{sec:theory}

\vspace{-10pt}
\subsection{Centroid estimation error}
\label{sec:error_bounds}
In this section, we establish finite-sample error bounds for the recovery of the directions $U_*$ under the model in Example 1, i.e., under squared error loss with $\|u_i\|_2 = 1$. To start, we establish bounds under the assumptions that the true $a_i$ are known and fixed. Then, we show how the results change when both $a_i$ and $u_i$ are estimated jointly. In a later section, we establish conditions under which our estimator can recover the clusters. Throughout this section, $(\widehat a,\widehat U)$ denotes a global minimizer of \eqref{eq:cluster-reparam}. Unless otherwise stated, each result holds for every such minimizer, and each probability statement holds simultaneously over all of them. By the equivalence noted in Section~\ref{sec:holdout}, the results for jointly estimated $a$ and $U$ also hold when the ridge parameter $\mu$ in \eqref{eq:general-reparam-full} is positive, with $\lambda$ replaced by $\lambda(1+\mu)$.

We start by stating our assumptions.
\begin{itemize}
\item[] \textbf{Assumption 1 (Data generating model).} Observation $x_i \in \mathbb{R}^p$ is a realization of the random variable 
$X_i = v_{*i} + \epsilon_i = a_{*i}u_{*i} + \epsilon_i$
where $a_{*i} = \|v_{*i}\|_2 > 0$, $u_{*i} = v_{*i}/a_{*i}$ and $\epsilon_{i} = (\epsilon_{i1}, \dots, \epsilon_{ip})^\top$ is a (mean zero) random vector satisfying Assumption 2. 
\end{itemize}
Note that Assumption 1 coheres with Example 1, and is the model assumed by, for example, \citet{tanwitten2015} in the context of standard convex clustering. 
\begin{itemize}
\item[] \textbf{Assumption 2 ($\sigma$-sub-Gaussian errors).} The errors $\epsilon_{ij}$ are independent, mean zero, $\sigma$-sub-Gaussian random variables, i.e., for some $\sigma>0$,
$\mathbb{E}\left\{ {\rm exp}(t\epsilon_{ij})\right\}\leq {\rm exp}\left(\sigma^2 t^2/2\right),$
for all $t \in \mathbb{R}$. 
\end{itemize}
Importantly, Assumption 2 does not require that errors are identically distributed. This allows for different observations to have different errors, assuming each is sub-Gaussian with variance proxy no greater than $\sigma^2$.  

We next need to define a number of important quantities. Throughout this section, we assume the weights $\gamma_{ij}$ are independent of the $X_i$. Let $M = \sum_{i<j} \mathbf{1}(\gamma_{ij} > 0)$ and let $D_{\gamma} \in \mathbb{R}^{M \times n}$ be a matrix with rows equal to $2^{-1/2}\gamma_{ij}(e_{i}- e_j)$ for each pair $(i,j)$ such that $\gamma_{ij}>0$. For a matrix $A$ with $m$th row $A_{m,\cdot}$, let $\|A\|_{1,2} = \sum_{m}\|A_{m,\cdot}\|_2$. With such a $D_{\gamma}$, the penalty from \eqref{eq:general-reparam-full} can be expressed as $\lambda \|D_{\gamma}U\|_{1,2}$. Let $J_\gamma \geq 1$ be the number of connected components of the graph with Laplacian $D_{\gamma}^\top D_{\gamma}$. If, for example, the corresponding graph is connected, then $J_\gamma=1$. Let $\varphi^+_{\rm min}(D_\gamma)$ be the smallest nonzero singular value of $D_\gamma$. 
Finally, define $T = D_{\gamma}{\rm diag}(a_{*i}^{-1})$ and let $t_{\rm max} = \max_{m \in [M]}\|T^+_{\cdot,m}\|_2$ be the maximum columnwise Euclidean norm of $T^+$, the Moore-Penrose pseudoinverse of $T$. 

We are now ready to state our first result, which assumes that the $a_{*i}$ are fixed and known. Let $a_{*\min} = \min_{i} a_{*i}$, $a_{*\max} = \max_{i} a_{*i}$, and let the notation $a \lesssim_\alpha b$ indicate that $a \leq C_\alpha b$ for constant $C_\alpha$ depending only on $\alpha$. 
\begin{prop}[Fixed $a_{*i}$ error bound]\label{prop_a_fixed}
Suppose Assumptions 1 and 2 hold, and let $\widehat{U}$ be a global minimizer of \eqref{eq:cluster-reparam} with $a$ fixed at the known $a_*$. If $\lambda \geq 2 \sigma t_{\rm max}\sqrt{2p \log(5) + 2 \log(2M/\alpha)}$, then with probability at least $1 - 2\alpha$, 
$$\|\widehat{U} - U_*\|_F^2 \leq  a_{*\min}^{-2}\left[ {4\sigma^2} \{pJ_\gamma + 2 \sqrt{pJ_\gamma \log(1/\alpha)} + 2 \log(1/\alpha)\} + 8\lambda \|D_{\gamma} U_*\|_{1,2}\right].$$
Taking $\lambda = 2 \sigma t_{\rm max}\sqrt{2p \log(5) + 2 \log(2M/\alpha)}$, this implies that for any $\alpha$, 
$$ \|\widehat{U} - U_*\|_F^2 \lesssim_{\hspace{1pt}\alpha} \sigma^2\frac{ p J_\gamma}{a_{*\min}^2} + \sigma\frac{ a_{*\max}\sqrt{p + \log(M)}}{a_{*\min}^2 \varphi^+_{\rm min}(D_\gamma)}\|D_\gamma U_*\|_{1,2}.$$
\end{prop}
 Proposition \ref{prop_a_fixed} does not require that $\widehat{U}$ is a global minimizer. Instead, it requires only that the objective in \eqref{eq:cluster-reparam}, with $a$ fixed at $a_*$, is no larger at $\widehat{U}$ than at $U_*$, so this result may also apply to certain local minimizers. The proof of Proposition \ref{prop_a_fixed} largely follows the same technique as in \citet{tanwitten2015}. Details can be found in the Supplementary Material.  This result reveals that when $\|D_\gamma U_*\|_{1,2}$ is small (i.e., when the weights and true clusters cohere), estimation error can be dominated by $(pJ_\gamma)/a_{*\min}^2$. 

 Next, we establish error bounds under jointly estimated $U$ and $a$. For this, we need to slightly refine our assumption on the errors. 
 \begin{itemize}
 \item[] \textbf{Assumption 3 (Sub-Gaussian errors with variance $\sigma_i^2$).} The errors $\epsilon_{ij}$ are independent, mean zero, $\sigma$-sub-Gaussian random variables. Moreover, for each $i \in [n]$, $\mathbb{E}(\epsilon_i \epsilon_i^\top) = \sigma_i^2 I_p$ for some $0\leq \sigma_i^2 \leq \sigma^2$. 
 \end{itemize}
Compared to Assumption 2, in Assumption 3, we add only that each component of $\epsilon_i$ has variance $\sigma_{i}^2$. This is natural, if for example, each component has a variance influenced by the scale $a_{*i}$. In the following result, define $p_{m,\alpha} = p + \log(5m/\alpha)$ for positive integer $m$ and $d_{\rm max} =  \max_m \|[D_{\gamma}^{+}]_{\cdot,m}\|_2$.
\begin{theorem}[Joint estimation error bound]\label{thm:main_errorbounds}
Suppose Assumptions 1 and 3 hold, and fix $\alpha\in(0,1/2)$.
There exist universal constants $C_0,C>0$ such that, if
$
  \lambda\geq C_0d_{\max}
 \{a_{*\max}\sigma\sqrt{p_{M,\alpha}}+\sigma^2p_{M,\alpha}\},$
then, with probability at least $1-2\alpha$,
\begin{align}
 \|\widehat U-U_*\|_F^2\leq C\bigg[
 &\frac{\lambda\|D_\gamma U_*\|_{1,2}}{a_{*\min}^2}
 +\frac{\sigma^2J_\gamma p_{J_\gamma,\alpha}}{a_{*\min}^2}+\frac{\sigma^4J_\gamma p_{J_\gamma,\alpha}}
 {a_{*\min}^4}
 +\frac{\sigma^2\sum_{i=1}^n
 \exp\{-a_{*i}^2/(2\sigma^2)\}}{a_{*\min}^2}
 \bigg].\notag
\end{align}
If, in addition, $\log J_\gamma\leq p,$
 $a_{*\min}\geq\sigma\sqrt{2\log(5n/\alpha)},$ $
 a_{*\max}\geq\sigma\sqrt{p_{M,\alpha}},$
and
$$\lambda = C_0d_{\max}\{a_{*\max}\sigma\sqrt{p_{M,\alpha}}+\sigma^2p_{M,\alpha}\},$$
then, on the same event,
\begin{equation}
 \|\widehat U-U_*\|_F^2
 \lesssim_\alpha
 \frac{\sigma^2J_\gamma p}{a_{*\min}^2}
 +
 \frac{\sigma a_{*\max}\sqrt{p+\log M}}
 {a_{*\min}^2\varphi_{\min}^+(D_\gamma)}
 \|D_\gamma U_*\|_{1,2}.\notag
\end{equation}
\end{theorem}
Theorem \ref{thm:main_errorbounds} reveals that in general, there is a price to pay for estimating the unknown scales.  This price is inflated if $a_{*\min}$ is especially small. 
However, under some relatively mild assumptions, we see that we can recover a rate similar to that with $a_{*i}$ known. 

\vspace{-10pt}
\subsection{Cluster recovery}
We study sufficient conditions for cluster recovery.
First, we establish a deterministic result that characterizes how
connectivity within clusters and separation between clusters can
ensure perfect recovery. Then, we show that by borrowing from results
in the previous section, we can obtain conditions for recovery with
high probability. We also show that post-hoc thresholding can yield
cluster recovery without exact fusion of the fitted directions.

Now, according to the model from Assumption 1, suppose
$\mathbb E(X_i)\neq0$ for all $i\in[n]$, and let
$w_{*1},\ldots,w_{*K}$ be the $K$ distinct unit length mean directions (i.e., at least one $u_{*i} = w_{*k}$ for each $k$).
Define
\[
\mathcal C_k
=
\left\{
i\in[n]:
\frac{\mathbb E(X_i)}{\|\mathbb E(X_i)\|_2}=w_{*k}
\right\},
\qquad k\in[K],
\]
where $\|w_{*k}\|_2=1$. Let $n_k=|\mathcal C_k|$ for
$k\in[K]$. Given a fitted value $\widehat U$, with unique rows
$\tilde u_1,\ldots,\tilde u_{\widehat K}$, define the estimated clusters as
$
\widehat{\mathcal C}_t
=
\{i\in[n]:\hat u_i=\tilde u_t\}$ for $t\in[\widehat K].
$
We say that $\widehat U$ perfectly recovers the clusters if
$\widehat K=K$ and there exists a permutation $\pi$ of $[K]$
such that
 $
\widehat{\mathcal C}_k=\mathcal C_{\pi(k)}$ for all $k\in[K].$

\begin{itemize}
\item[]\textbf{Assumption 4 (Within-cluster connectivity).}
For all $k\in[K]$, the graph with vertex set $\mathcal C_k$
and edge set
$\{(i,j)\in\mathcal C_k\times\mathcal C_k: i<j,\ \gamma_{ij}>0\}$
is connected.
\end{itemize}

Assumption 4 does not require that every pair of $u_i$ in a cluster are penalized, but does require that the corresponding graph
is connected. This could be satisfied by taking all weights to be
positive, but this would come at a cost, as we characterize momentarily.

Our results depend on the following quantities. We use the convention $\gamma_{ji}=\gamma_{ij}$.
Let
 $
\gamma_k^{\mathrm{out}}
=
\max_{i\in\mathcal C_k}
\sum_{j\notin\mathcal C_k}\gamma_{ij}.$
For each cluster with $n_k\geq2$, define
$$
\eta_k
=
\min_{\mathcal{B}\subsetneq\mathcal C_k, |\mathcal{B}| \geq 1}
\frac{
n_k\sum_{i\in \mathcal{B},\ j\in\mathcal C_k\setminus \mathcal{B}}
\gamma_{ij}
}{
2|\mathcal{B}|(n_k-|\mathcal{B}|)
}.
$$
Intuitively, $\eta_k$ quantifies how ``strongly'' the least connected
parts of cluster $k$ are connected through the $\gamma_{ij}$. If, for example, every pair of
distinct vertices within the cluster has the same weight
$\gamma>0$, then $\eta_k=n_k\gamma/2$. Under Assumption 4, if the
minimum positive within-cluster weight is at least $\gamma_{\min}>0$, then
$\eta_k\geq2\gamma_{\min}/n_k$. Finally, define
$
\xi_k
=
\max_{i\in\mathcal C_k}\|x_i\|_2^2.
$

\begin{lemma}[Fusion within clusters]
\label{lemma:fusion}
Suppose that Assumption 4 holds, $n_k\geq2$, and
$\eta_k>\gamma_k^{\mathrm{out}}$ for every $k\in[K]$. If
$
\lambda>
\max_{k\in[K]}
(\sqrt2\,\xi_k)/
     (\eta_k-\gamma_k^{\mathrm{out}})$,
then $\hat u_i=\hat u_{i'}$ for all $(i,i')\in\mathcal C_k\times\mathcal C_k$ and every $k\in[K]$.
\end{lemma}

Lemma~\ref{lemma:fusion} ensures that, when
$\eta_k>\gamma_k^{\mathrm{out}}$ for every cluster, taking $\lambda$
sufficiently large will result in fusion within each cluster.
Intuitively, $\eta_k-\gamma_k^{\mathrm{out}}$ balances the strength of
connections within a cluster, weighted by the corresponding
$\gamma_{ij}$, with how strongly we penalize differences across
clusters. In an idealized scenario, we would only have
$\gamma_{ij}>0$ if $i$ and $j$ belonged to the same cluster, in
which case $\gamma_k^{\mathrm{out}}=0$. The magnitude of the $x_i$ also
has an impact: larger values of $\xi_k$ increase the
sufficient lower bound on $\lambda$ for complete fusion.

To explain our next result, we need to define
$
L_k(w)
=
-\frac12\sum_{i\in\mathcal C_k}(x_i^\top w)_+^2$. This is the profiled squared error loss
evaluated over only points in $\mathcal C_k$, up to an additive
constant independent of $w$. We also define
\[
\Delta_{jk}
=
\frac12
\min_{\|w\|_2=1}
\left[
\left\{
L_k(w)-\min_{\|v\|_2=1}L_k(v)
\right\}
+
\left\{
L_j(w)-\min_{\|v\|_2=1}L_j(v)
\right\}
\right],
\qquad 1\leq j<k\leq K.
\]
The quantity $\Delta_{jk}\geq0$ measures half the increase in
the unpenalized profiled loss when clusters $k$ and $j$ are
forced to share the same direction 
$(
\min_{\|w\|_2=1}\{L_k(w)+L_j(w)\})$,
relative to when they are allowed separate directions 
($
\min_{\|v_k\|_2=\|v_j\|_2=1}
\{L_k(v_k)+L_j(v_j)\})$.
If $\Delta_{jk}=0$, for example, this implies that a common
direction is optimal for both clusters. A larger $\Delta_{jk}$
means that sharing the same direction leads to a larger increase
in the unpenalized profiled loss. Intuitively, $\Delta_{jk}$
quantifies the separation between clusters. It depends on the
angle between $w_{*j}$ and $w_{*k}$, as well as the scales,
cluster sizes, and realized errors.

\begin{lemma}[Antifusion between clusters]
\label{lemma:antifusion}
Suppose that $\widehat U$ is constant
within each $\mathcal C_k$ (e.g., under the conditions of
Lemma~\ref{lemma:fusion}). If
$\lambda(n_j\gamma_j^{\mathrm{out}}+n_k\gamma_k^{\mathrm{out}})<\sqrt2\,\Delta_{jk}$
for every $1\leq j<k\leq K$,
then $\hat u_i\neq\hat u_{i'}$ for all $(i,i')\in\mathcal C_j\times\mathcal C_k$
with $j\neq k$.
\end{lemma}

Lemma~\ref{lemma:antifusion} is deterministic. It says that,
once the estimated directions are fused within each true cluster,
choosing $\lambda$ sufficiently small relative to the separation
$\Delta_{jk}$ and the weights between clusters prevents fusion
across clusters. 

Together, Lemmas~\ref{lemma:fusion} and
\ref{lemma:antifusion} illustrate a Goldilocks effect of tuning. 
We need $\lambda$ sufficiently large to fuse directions within
a cluster, but not so large that directions across clusters are
fused. For fixed weights, larger values of $\Delta_{jk}$ permit
a larger tuning parameter in the sufficient condition for
separation between clusters. In the context of convex clustering, this phenomenon was established in \citet{panahi2017clustering} and \citet{sun2021convex}, and discussed at length in \citet{chi2026why}.  We can combine these results to
obtain the following theorem.

\begin{theorem}[Perfect recovery interval]
\label{thm:cluster-recovery}
Suppose Assumption 4 holds, $n_k\geq2$, and
$\eta_k>\gamma_k^{\mathrm{out}}$ for every $k\in[K]$. If
$$
\lambda>\max_{k\in[K]}
\frac{\sqrt2\,\xi_k}
     {\eta_k-\gamma_k^{\mathrm{out}}}
\quad\text{and}\quad
\lambda(n_j\gamma_j^{\mathrm{out}}+n_k\gamma_k^{\mathrm{out}})<\sqrt2\,\Delta_{jk}
\ \text{ for every } 1\leq j<k\leq K,
$$
then $\widehat U$ perfectly recovers the clusters. Note that no such $\lambda$ may exist. 
\end{theorem}

Finally, we relate cluster recovery to the estimation bounds from the
previous section. Define
$
n_{\min}=\min_{k\in[K]}n_k$ and $
\delta_*=\min_{1\leq j<k\leq K}
       \|w_{*j}-w_{*k}\|_2.$
\begin{corol}[Recovery with high probability]
\label{cor:recovery-probability}
Suppose Assumptions 1, 3, and 4 hold, the weights are independent of the $X_i$, and $K \geq 2$. Suppose also that $n_k\geq2$ and
$\eta_k>\gamma_k^{\mathrm{out}}$ for every true cluster $\mathcal C_k$. For $0<\alpha<1$, let $\rho_\alpha$ be a deterministic bound
such that, with probability at least $1-\alpha/2$, every
global minimizer satisfies
$
\|\widehat U-U_*\|_F^2\leq \rho_\alpha $ (e.g., the first bound in Theorem \ref{thm:main_errorbounds}, which depends on $\lambda$).
Define $
a_{*\max,k}=\max_{i\in\mathcal C_k}a_{*i}$.
If $$
\lambda>
\max_k
\frac{\sqrt2\,(a_{*\max,k}+\sigma\{\sqrt p+\sqrt{2\log(2n/\alpha)}\})^2}
     {\eta_k-\gamma_k^{\mathrm{out}}} \quad \text{ and }\quad 
\rho_\alpha<\frac{n_{\min}\delta_*^2}{2},$$
then, with probability at least $1-\alpha$, $\widehat U$ perfectly recovers the true clusters.
\end{corol}
The proof of the corollary is simple. In effect, small centroid estimation error essentially precludes the possibility of merging across clusters, given that within clusters there is no error. The lower bound on $\lambda$ from the previous results is still required, whereas the upper bound is now implicit in the condition on $\rho_\alpha$, since $\rho_\alpha$ will generally increase with $\lambda$. 

\begin{corol}[Recovery by thresholding]
\label{cor:recovery-threshold}
Suppose Assumption 4 holds and $K\geq2$. For any $\widehat U\in\mathbb R^{n\times p}$ satisfying $\|\widehat U-U_*\|_F^2<\delta_*^2/8$, the extraction rule of Section~\ref{sec:hard-clustering}, applied to $\widehat U$ with $\tau=\delta_*/2$, returns the true clusters $\mathcal C_1,\dots,\mathcal C_K$.
\end{corol}
By Theorem~\ref{thm:main_errorbounds}, the condition of
Corollary~\ref{cor:recovery-threshold} holds for every global minimizer with probability at least
$1-2\alpha$ whenever the first bound therein is less than $\delta_*^2/8$.

\vspace{-10pt}
\section{Simulation studies}
\label{sec:sim-clustering}

We evaluate our estimator (ABC, for angle-based clustering) under two settings. Setting I is the least squares model of Example 1, with observations that follow the model of Section~\ref{sec:theory} and a direction that varies within each cluster. Setting II is the Poisson model of Example 2, with observations that are counts with varying depth and a compositional gradient within each cluster. Each design is run across $100$ replicates, paired across the levels of difficulty. 

\begin{figure}[!t]
\centering
\includegraphics[width=\textwidth]{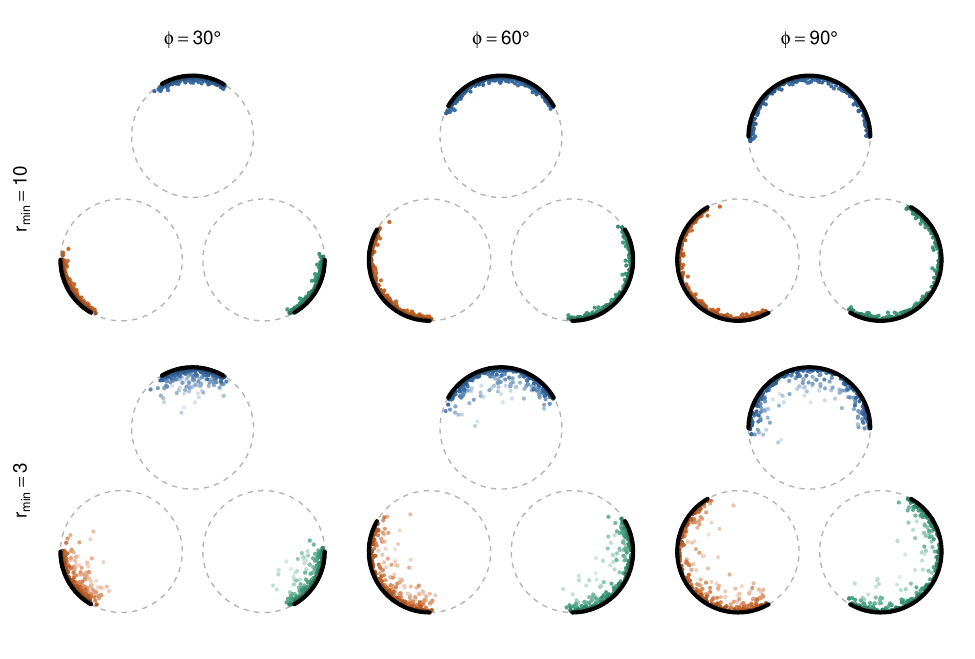}
\caption{A two-dimensional analogue of Setting I ($p = 2$) with $r_{\min}=10$ (top) and $r_{\min}=3$ (bottom) for $\phi=30^\circ$, $60^\circ$ and $90^\circ$.}
\label{fig:dgp}
\end{figure}

\vspace{-10pt}
\subsection{Competing methods and performance measures}
For Setting I, we evaluate our proposed estimator against $k$-means, Gaussian mixture model (GMM), and convex clustering. Each method is applied to the raw rows of $X$ and to the rows scaled to unit length ($\ell_2$). We also include hierarchical clustering with Ward's linkage on the $\ell_2$ rows. Each method selects its own number of clusters. Competitors of Setting II are described in Section~\ref{sec:sim-counts} and details of all competitors can be found in the Supplementary Material. For both settings, we report the adjusted Rand index (ARI). In Setting I, we additionally report the direction error: $n^{-1}\sum_{i=1}^n\|\hat u_i-u_{*i}\|_2^2$. Here $\hat u_i$ is the fitted direction for our proposed estimator and the normalized fitted row for convex clustering on the $\ell_2$ rows. For the other methods applied to the $\ell_2$ rows, it is the normalized mean of those rows in the cluster of row $i$. Methods applied to the raw rows give no direction estimate. We provide $\hat K$ and absolute ARI in the Supplementary Material.

\vspace{-10pt}
\subsection{Example 1 with within-cluster heterogeneity}
We set $n=900$, $p=20$, and three clusters each with $300$ rows. For each replicate, we draw six orthonormal vectors $v_{1a},v_{1b},\ldots v_{3a},v_{3b}$. For row $i$ in cluster $k$, the true direction is $u_{*i}=\cos(\theta_i)v_{ka}+\sin(\theta_i)v_{kb}$ with $\theta_i\sim\mathrm{Uniform}(-\phi,\phi)$. The observed $i$th row is $x_i=a_{*i}u_{*i}+\epsilon_i$ with $\epsilon_i\sim \mathrm{N}_p(0,I_p)$. The scale of each row is independently set to $a_{*i}=40$ with probability $1/5$, and otherwise $a_{*i}\sim\mathrm{Uniform}(r_{\min},20)$. We vary the difficulty of the settings by considering $r_{\min}\in\{3,5,10\}$ and $\phi\in\{30^\circ,60^\circ,90^\circ\}$. Here, a larger $\phi$ spreads each cluster in a wider range of directions and smaller $r_{\min}$ makes the noise larger relative to the signal. Cluster $k$'s directions lie in its own plane spanned by $v_{ka}$ and $v_{kb}$. The planes of different clusters are therefore orthogonal and the true directions of different clusters are $90^\circ$ apart. Figure~\ref{fig:dgp} illustrates the data generating process for Setting I in two dimensions. 

\begin{figure}[!t]
\centering
\includegraphics[width=\textwidth]{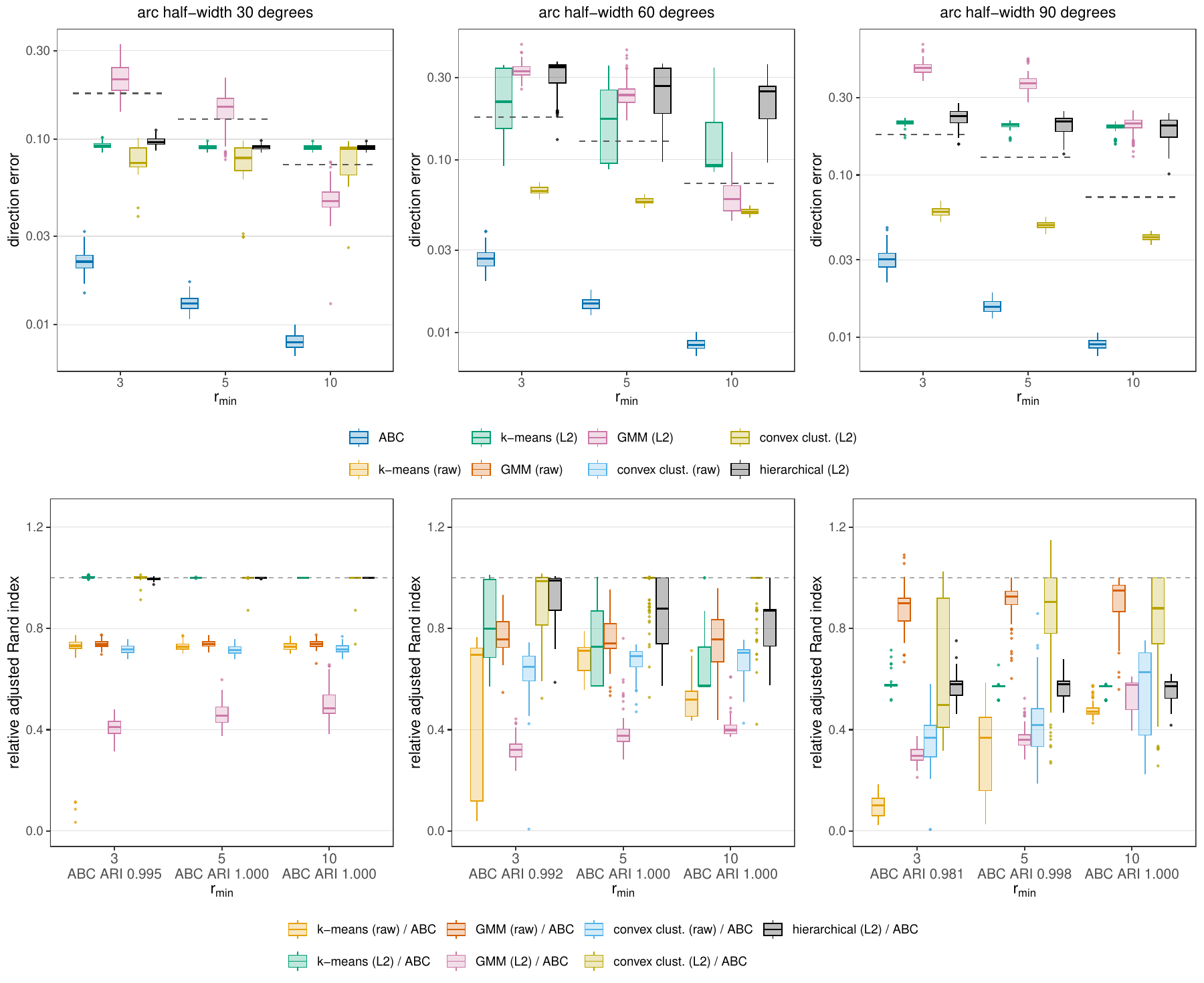}
\caption{Setting~I. Boxplots of the direction error (top) and of the adjusted Rand index of each competitor relative to the proposed method (competitor ARI divided by the ARI of the proposed method in the same replicate; bottom) across $100$ replicates, for $r_{\min}\in\{3,5,10\}$ and $\phi\in\{30^\circ,60^\circ,90^\circ\}$. The dashed line at one marks equal performance.}
\label{fig:sim-arcs}
\end{figure}

Results can be seen in Figure~\ref{fig:sim-arcs}. The direction error of our proposed estimator lies between $0.008$ and $0.030$ across all settings. As $r_{\min}$ increases, the direction error decreases. Competitors have greater direction error, with convex clustering being the strongest competitor in all but one setting. The ARI of our proposed estimator is at least $0.981$ in all nine settings with the smallest variance across almost all settings. Some competitors, such as $k$-means, hierarchical clustering, and convex clustering on the $\ell_2$ rows can recover the true cluster assignments under $\phi = 30^\circ$ but do not perform well under more challenging settings as $\phi$ increases. Our proposed estimator is the only method that consistently recovers the true cluster assignments and attains the lowest direction errors across all settings.

\vspace{-10pt}
\subsection{Example 2 with within-cluster compositional gradients}
\label{sec:sim-counts}
In this setting, we evaluate the proposed estimator under the Poisson model of Example 2
(Section~\ref{sec:methodology}), with data that mimic the microbiome data of Section~\ref{sec:microbiome}.
We set $K=3$ clusters with $n_k = 300$ samples each and $p=60$ taxa, and the counts are $x_{ik}\sim\mathrm{Poisson}(a_{*i}u_{*ik})$.
All samples share a baseline composition $b\sim\mathrm{Dirichlet}(1,\ldots,1)$.
Each cluster $m$ has its own set $S_m$ of $10$ taxa whose log abundance is increased by $\beta$. All clusters share a gradient along which abundance shifts from one set of $10$ taxa, $G_A$, to another, $G_B$. For sample $i$ in cluster $m$, $
  \log u_{*i}=\log b+\beta\,\mathbf{1}_{S_m}+g\,(t_i-\tfrac12)\,(\mathbf{1}_{G_B}-\mathbf{1}_{G_A})+c_i$
   with  $t_i\sim\mathrm{Uniform}(0,1),$
where $\mathbf{1}_S$ is the indicator vector of $S$ and $c_i$ normalizes $u_{*i}$ to the simplex. 
The depths are log-uniform on $[2{,}000,\,20{,}000]$. Here, $\beta$ controls the separation between clusters and $g$ controls the length of each cluster.
When $g=0$, the clusters are compact, and for $g>\beta$ each cluster is longer than the distance between clusters. We vary $g\in\{0,3,4,5\}$ and $\beta\in\{1.5,1,0.75\}$. We compare the proposed method with $k$-means on the proportions $x_i/\sum_kx_{ik}$, on the centered log-ratio (CLR) transformed rows and on the raw counts, hierarchical clustering on the proportions, the Dirichlet-multinomial mixture \citep{holmes2012dirichlet}, and spectral clustering on the same weight graph as the proposed method. 
\begin{figure}[!t]
\centering
\includegraphics[width=\textwidth]{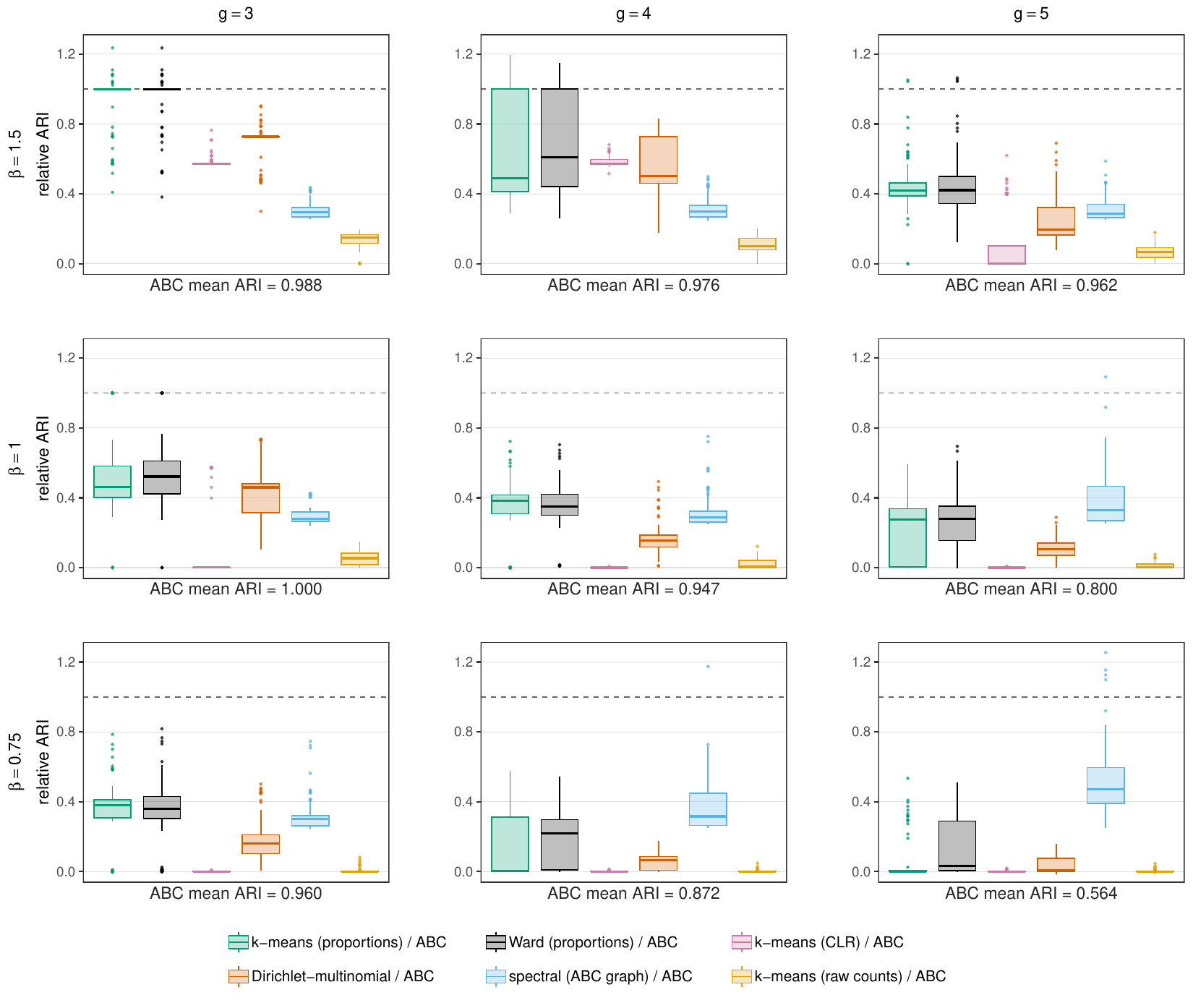}
\caption{Setting~II. Boxplots of the adjusted Rand index of each competitor relative to the proposed method (competitor ARI divided by the ARI of the proposed method in the same replicate) across $100$ replicates, for $\beta\in\{1.5,1,0.75\}$ (rows) and $g\in\{3,4,5\}$ (columns). The dashed line at one marks equal performance.}
\label{fig:sim-counts}
\end{figure}

Results can be seen in Figure~\ref{fig:sim-counts}. With compact clusters ($g=0$; see the Supplementary Material), every method except $k$-means on the raw counts recovers the clusters (ARI at least $0.996$). In particular, $k$-means on the raw counts has ARI between $0.05$ and $0.21$. 
When the clusters are ``longer'', the proposed method has ARI at least $0.947$ in five of the six settings with $\beta \geq 1$. With $\beta=1.5$, hierarchical clustering is the strongest competitor at $g=3$, but its performance drops sharply for longer clusters.
When $\beta=1$, no competitor exceeds an ARI of $0.55$. Spectral clustering on the proposed method's graph has ARI near $0.30$ in every setting with a gradient. 
With $\beta=0.75$, our proposed method has an ARI of $0.96$, $0.87$ and $0.56$ for $g= 3,4$ and $5$ respectively. This is when the clusters are the closest and thus no competitor has an ARI value greater than $0.34$.

\vspace{-10pt}
\section{Applications}
\label{sec:realdata}

\vspace{-10pt}
\subsection{Hyperspectral imaging data analysis}
\label{sec:pavia}
\begin{figure}[!t]
\centering
\includegraphics[width=\textwidth]{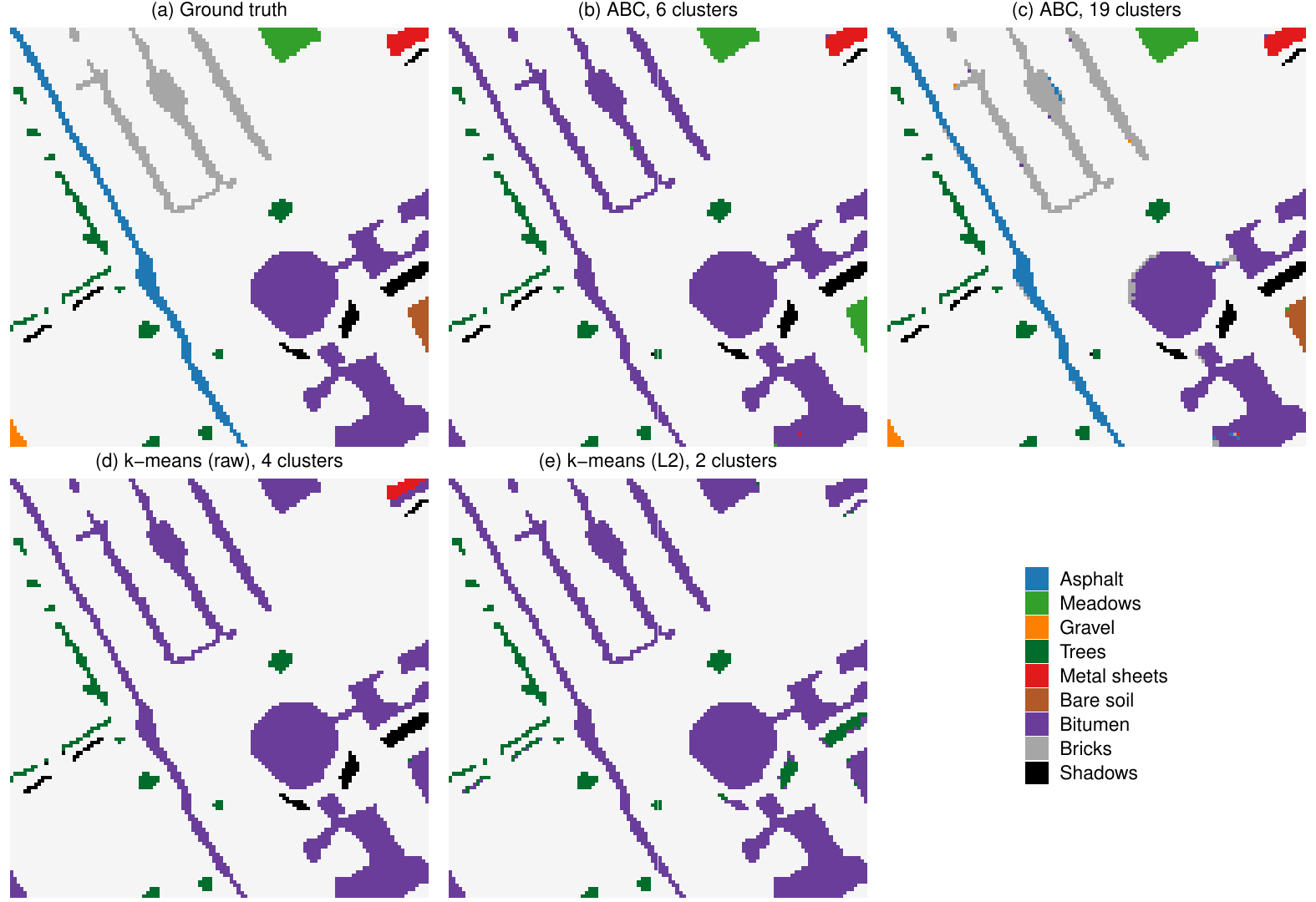}
\caption{Pavia University. (a) Ground truth. (b) ABC with 6 clusters. (c) ABC with 19 clusters. (d) $k$-means with 4 clusters. (e) $k$-means, unit length, with 2 clusters.}
\label{fig:pavia-abc}
\end{figure}

\begin{table}[t]
\centering
\caption{$120\times120$ region of the Pavia University data. (Top rows) Partitions of a single fit of ABC at the $\lambda$ chosen by hold-out validation, for ranges of $\tau$ over which $K$ is constant. We only report the results for ranges of $\tau$ where the cluster assignments do not change and are stable across a range of values. Clusters with at most 0.5\% of the pixels are not counted, and their pixels are assigned to the cluster with the closest fitted direction (Supplementary Material).
(Middle rows) Competitors with their own choice of $K$, and (Bottom rows) $k$-means with the $K$ chosen to maximize the ARI.}
\label{tab:pavia}
\begin{tabular}{lcrr}
\hline
Method & $\tau$ & $K$ & ARI \\
\hline
 & $[0.25, 0.44]^{*}$ & 3 & 0.239 \\
 & $[0.15, 0.25]$ & 4 & 0.245 \\
 & $[0.077, 0.15]$ & 5 & 0.245 \\
ABC (Example 1) & $[0.038, 0.077]$ & 6 & 0.364 \\
 & $[0.019, 0.038]$ & 7 & 0.364 \\
 & $[0.012, 0.016]$ & 10 & 0.359 \\
 & $[0.0076, 0.0093]$ & 19 & \textbf{0.892} \\
\hline
$k$-means, raw & -- & 4 & 0.229 \\
$k$-means, unit length & -- & 2 & 0.169 \\
Convex clustering, raw & -- & 6 & 0.248 \\
Convex clustering, unit length & -- & 147 & 0.359 \\
\hline
$k$-means, raw + best $K$ & -- & 7 & 0.646 \\
$k$-means, unit length + best $K$ & -- & 8 & 0.635 \\
\hline
\multicolumn{4}{l}{\footnotesize $^{*}$Contains $\tau=0.39$, the value given by the extraction rule.}
\end{tabular}
\end{table}

For the hyperspectral imaging application, we analyze the Pavia University scene collected by the ROSIS sensor \citep{pavia}. The goal is to cluster pixels by their land cover, where each pixel is a reflectance spectrum with $p=103$ bands. The scene has ground truth for nine land cover classes. We analyze a $120 \times 120$ region containing $n=2{,}608$ labeled pixels from all nine classes. We fit the least squares loss version of Section~\ref{sec:methodology} to the raw spectra. Since spatial information is available, the weights in Section~\ref{sec:weight-construction} are computed for spatially adjacent neighborhood around each pixel as in \citet{koo2025unified}.

At the $\lambda$ chosen by hold-out validation, the extraction rule of Section~\ref{sec:hard-clustering} gives three clusters, which mixes several classes (Table~\ref{tab:pavia}).
Along with the tuning parameter $\lambda$, the extraction rule also depends on the threshold $\tau$.
A nested family of partitions $\hat{\mathcal{P}}(\tau)$ is made, where $\hat{\mathcal{P}}(\tau)$ is obtained by removing the edges whose fitted endpoints are farther apart than $\tau$ (Section~\ref{sec:hard-clustering}). 
This can be seen as an analogue to cutting the dendrogram at different heights. The hold-out criterion selects $\lambda$ without referencing the clusters and for each $\tau$, we use the same fit at the chosen $\lambda$.
Smaller values of $\tau$ give finer partitions. For $\tau \in [0.038, 0.077]$, there are 6 clusters, which group meadows, trees, painted metal sheets and shadows, and man-made materials with bare soil (Figure~\ref{fig:pavia-abc}(b)).
For $\tau \in [0.0076, 0.0093]$, there are 19 clusters (Figure~\ref{fig:pavia-abc}(c)). The ARI is $0.89$ in this range. 

We compare our method with those of $k$-means and convex clustering and results can be found in Table~\ref{tab:pavia}. Here, we see that ABC with both the default $\tau$ and $\lambda$ chosen by hold-out validation leads to an ARI better than either practical version of $k$-means. When we lower $\tau$ to allow for more clusters, we eventually see that we obtain an ARI near 0.9. In contrast, the best case performance of $k$-means yields an ARI of only 0.646. 

\vspace{-10pt}
\subsection{Human Microbiome Project data analysis}
\label{sec:microbiome}

\begin{table}[t]
\centering
\caption{Human Microbiome Project data, four body sites. Values are averages over five random seeds; $\hat K$ and the cross-site errors are given as ranges when they vary. Proportions are $x_{ik}/\sum_k x_{ik}$ and $\sqrt{\text{Proportions}}$ are $(x_{ik}/\sum_k x_{ik})^{1/2}$.}
\label{tab:microbiome}
\resizebox{\textwidth}{!}{%
\begin{tabular}{llccccc}
\toprule
Method & Input & $\hat K$ & cross-site errors & homogeneity & completeness & ARI \\
\midrule
ABC (Example 2) & {Raw} & {12--13} & {2} & {0.990} & {0.840} & {0.949} \\
\addlinespace
$k$-means & Raw & 3 & 666 & 0.053 & 0.326 & 0.008 \\
$k$-means & CLR & 2 & 447 & 0.383 & 0.892 & 0.348 \\
$k$-means & Proportions & 3--5 & 510--543 & 0.223 & 0.489 & 0.120 \\
$k$-means & $\sqrt{\text{Proportions}}$ & 5 & 6--27 & 0.956 & 0.881 & 0.940 \\
\addlinespace
Gaussian mixture & Raw & 7 & 254 & 0.604 & 0.448 & 0.508 \\
Gaussian mixture & CLR & 7 & 136 & 0.732 & 0.655 & 0.711 \\
Gaussian mixture & Proportions & 8 & 85 & 0.841 & 0.603 & 0.637 \\
Gaussian mixture & $\sqrt{\text{Proportions}}$ & 6 & 22--30 & 0.918 & 0.837 & 0.906 \\
\addlinespace
Hierarchical & Raw & 3 & 696 & 0.024 & 0.270 & 0.003 \\
Hierarchical & CLR & 2 & 442 & 0.398 & 0.917 & 0.362 \\
Hierarchical & Proportions & 4 & 568 & 0.185 & 0.453 & 0.085 \\
Hierarchical & $\sqrt{\text{Proportions}}$ & 5 & 5 & 0.980 & 0.920 & 0.966 \\
\addlinespace
Convex clustering & Raw & 907 & 80 & 0.889 & 0.187 & 0.002 \\
Convex clustering & CLR & 579 & 30 & 0.939 & 0.233 & 0.079 \\
Convex clustering & Proportions & 605--1{,}034 & 0 & 1.000 & 0.220 & 0.065 \\
Convex clustering & $\sqrt{\text{Proportions}}$ & 533 & 0 & 1.000 & 0.254 & 0.103 \\
\addlinespace
Dirichlet-multinomial & Raw & 5--8 & 25--30 & 0.949 & 0.760 & 0.823 \\
\bottomrule
\end{tabular}}
\end{table}

To demonstrate the performance of our proposed estimator on count data, we apply the Poisson version of the proposed estimator to 16S rRNA data from the Human Microbiome Project \citep{hmp2012structure}. After preprocessing, there are $p=2608$ OTUs and $n=1039$ samples from four body sites (stool, saliva, crease and fornix). Preprocessing steps include retaining only the OTUs that are present in at least 25\% of the samples of at least one site, with mean relative abundance of at least $10^{-4}$ in that site. The competitors are $k$-means, a Gaussian mixture, hierarchical clustering, convex clustering, and Dirichlet-multinomial mixture. All the competitors except the Dirichlet-multinomial mixture are applied to the raw counts, the centered log-ratio transform (CLR), the proportions $x_{ik}/\sum_{k}x_{ik}$ and their square-root proportions $(x_{ik}/\sum_{k}x_{ik})^{1/2}$. 

Results can be seen in Table~\ref{tab:microbiome}. Our proposed estimator, which we use the raw counts, attains an ARI of $0.949$. The performance of the competitors depends on the data representation, which is consistent with the findings of \citet{shi2022performance}. The ARI of $k$-means ranges from $0.008$ to $0.940$, and that of the Gaussian mixture ranges from $0.508$ to $0.906$. The usual transformation for compositional data, CLR, is not among the best across all competitors. The best competitors are when using the square-root transformation, which a user cannot typically identify as the optimal transformation without knowing the true labels. Hierarchical clustering on square-root has the highest ARI at $0.966$. The difference lies in the fornix, which the proposed estimator divides into five clusters where each one is represented by different \textit{Lactobacillus} OTUs. Hierarchical clustering on square-root separates the fornix into two clusters. The proposed estimator has fewer cross-site errors (two against five) and higher homogeneity ($0.990$ against $0.980$) than hierarchical clustering on square-root. Our proposed estimator also has consistent performance, with ARI between $0.89$ and $0.96$ for every $\hat K$ from $8$ to $16$, whereas hierarchical clustering on square-root has ARI of $0.80$, $0.72$ and $0.41$ for $\hat K$ from $8$, $12$, and $16$. 

\vspace{-10pt}
\section{Discussion}
\label{sec:discussion}
One extension of convex clustering is convex biclustering, where both rows and columns of a data matrix  $X \in \mathbb{R}^{n \times p}$ are to be clustered. In this context, $X$ could have a scale for each column as well as for each row. Our proposed method can be extended for biclustering by modeling the mean of $x_{ij}$ as $a_i m_{ij}b_j$, where $a_i$ and $b_j$ are the scales for the $i$th row and $j$th column.
$M = (m_{ij})$ is a block matrix where the blocks represent the row and column clusters.
We would penalize the angles between both the rows and the columns of $M$. This would be analogous to \citet{chi2017convex}.
The scales and $M$ are determined up to a rescaling factor, so a question of identifiability exists.

\subsubsection*{Acknowledgements}
A.\ J.\ Molstad's research was supported in part by a grant from the National Science Foundation (DMS-2413294). The authors thank Eric Chi for helpful conversations and suggestions. The authors also thank Jeonghwan Lee for a discussion about potential extensions. 

\subsubsection*{Generative AI usage disclosure}
Generative AI tools, including Claude Fable 5 and ChatGPT 6 Astra, were used for (i) debugging and rewriting parts of the code, (ii) implementing simulation studies and real data analyses, (iii) refining the proof strategy of Theorem 1, (iv) improving bounds in Section 5.2 (in particular, obtaining the inequality where $\eta_k$ arises), and (v) proofreading. The authors have verified the correctness of all code and all theoretical results, and claim full responsibility for the content of this work.

\singlespacing
\bibliography{references_abc.bib}

\end{document}